\pdfoutput=1
\documentclass{article}
\PassOptionsToPackage{dvipsnames,svgnames}{xcolor}

\usepackage{arxiv}

\usepackage{amsthm,amsmath,amsfonts,amssymb}
\usepackage[authoryear]{natbib}
\usepackage[colorlinks,citecolor=blue,urlcolor=blue,backref=page]{hyperref}
\usepackage{graphicx}
\usepackage{placeins}

\usepackage[utf8]{inputenc}
\usepackage[T1]{fontenc}
\usepackage{booktabs,makecell,multirow}
\usepackage{bm,dsfont,diagbox}
\usepackage{subcaption}
\usepackage[normalem]{ulem}
\usepackage{tikz}
\usepackage{float}
\usepackage[export]{adjustbox}
\usepackage{siunitx}
\usetikzlibrary{automata,positioning,arrows.meta}
\usepackage{mathtools}
\mathtoolsset{showonlyrefs=true}
\usepackage[dvipsnames,svgnames]{xcolor}

\theoremstyle{plain}

\theoremstyle{definition}

\title{Bayesian Model Selection for Nonhomogeneous Hidden Semi-Markov Models with a Random Number of Regimes}  \newcommand{\authorblock}[1]{\begin{minipage}[t]{0.45\textwidth}\centering #1\end{minipage}}

\author{
\authorblock{Riccardo Racca \\ \mdseries
  Department of Mathematical Sciences\\
  Politecnico di Torino\\
  Turin, 10129, Italy \\
  \texttt{riccardo.racca@polito.it}}
  \And
\authorblock{Martina Amongero \\ \mdseries
  Department of Mathematical Sciences\\
  Politecnico di Torino\\
  Turin, 10129, Italy \\
  \texttt{martina.amongero@polito.it}}
  \And
\authorblock{Marco Mingione \\ \mdseries
  Department of Sports, Human and Health Sciences\\
  Università degli Studi di Roma ``Foro Italico''\\
  Rome, 00135, Italy \\
  \texttt{marco.mingione@uniroma4.it}}
  \And
\authorblock{Gianluca Mastrantonio \\ \mdseries
  Department of Mathematical Sciences\\
  Politecnico di Torino\\
  Turin, 10129, Italy \\
  \texttt{gianluca.mastrantonio@polito.it}}
}

\begin{document}
\maketitle

\begin{abstract}
We propose a Bayesian approach to model selection for sequential data observed at equally spaced times within a nonhomogeneous hidden semi-Markov model framework, where the underlying dynamics depend on both elapsed dwell-time and exogenous covariates. The method addresses two related problems: the selection of the latent-process dynamics and the estimation of the number of regimes. First, we assign horseshoe priors to the dwell-time and covariate coefficients, allowing the data to identify the relevant components of the latent dynamics and select among homogeneous and nonhomogeneous hidden Markov and semi-Markov specifications, as well as regime-specific combinations of these models. Second, the number of regimes is treated as unknown through a mixture-of-finite-mixtures prior, while retaining a finite set of possible destinations in the switching probabilities. Posterior inference relies on a Markov chain Monte Carlo algorithm that directly updates the latent path, without requiring any approximation of the dwell-time distribution. The proposal is tested on simulated data to assess its ability to recover the number of regimes and the underlying latent-process specification. Finally, we apply the proposed approach to GPS trajectory data of a red fox, using a step-and-turn emission distribution to describe its movement and investigate possible different behavioural regimes.
\end{abstract}


\section{Introduction}\label{sec:intro}
Sequential data from real-world applications often exhibit heterogeneity that cannot be adequately described by a single distribution. A natural way to account for such heterogeneity is to assume that observations arise from different distributions over time, reflecting an underlying process that switches between distinct behaviours, commonly referred to as \textit{states} or \textit{regimes}. Hidden Markov models (HMMs) provide a well-established framework for this purpose \citep{Baum1966,Rabiner1989}; however, they rely on two restrictive assumptions: first, the time spent in a regime, referred to as the dwell-time, follows a geometric distribution, implying that the probability of leaving a regime does not depend on the time already spent in it; second, transition probabilities are constant over time and do not account for external conditions. Hidden semi-Markov models (HSMMs) relax the first assumption by allowing more general dwell-time distributions \citep{Guédon2003,Johnson2012}, whereas nonhomogeneous hidden Markov models (NH-HMMs) allow transition probabilities to depend on external covariates \citep{Hughes1999}. Eventually, nonhomogeneous hidden semi-Markov models (NH-HSMMs) combine both extensions, allowing regime dynamics to depend on both elapsed dwell-time and exogenous covariates \citep{Langrock2013,lagona2024,koslik2025,Ricciotti2025,mingione2026}. In particular, the recent NH-HSMM formulation by \citet{lagona2024} incorporates both effects directly into the transition probabilities through regression coefficients, with homogeneous and nonhomogeneous HMMs and HSMMs as special cases obtained by setting the corresponding coefficient blocks to zero.

NH-HSMMs and their special cases have found applications in several fields \citep{Hadj2023,Wang2023,nicol2023flywaynet}, especially in environmental research, where they have been successfully employed in studies of ocean regime shifts \citep{economou2019hidden,mingione2026copula}, multivariate pollutant concentrations \citep{merlo2022quantile, mingione2026} and GPS tracking data of animal movements \citep{pohle2022flexible}. The latter represent a particularly relevant application, where tracking devices record the position of an animal at regular times over long periods, during which the animal typically alternates between behaviours such as resting, foraging and travelling \citep{Patterson2008}. Although these behaviours are not directly observed, they influence the characteristics of the recorded movement and can therefore be represented through latent regimes \citep{Langrock2012}. 

Despite their flexibility, NH-HSMMs involve several modelling choices that are intrinsically related and, most importantly, rarely known in advance. These include the roles of elapsed dwell-time and exogenous covariates in determining regime transitions, as well as the number of regimes required to describe the latent process. Such choices are often fixed before the analysis or investigated by fitting and comparing separate candidate models, but neither strategy is entirely satisfactory: fixing the model structure a priori may lead to an unnecessarily restrictive representation of the latent dynamics, while testing all possible candidate specifications easily becomes unfeasible, as the combinations rapidly increase with the number of regimes and covariates. For instance, an additional regime may capture heterogeneity that could otherwise be explained by covariate-dependent transitions or non-geometric dwell-time distributions. Consequently, information criteria may favour an unnecessarily large number of regimes when the latent dynamics are misspecified \citep{Pohle2017}, suggesting that the number of regimes cannot be selected independently of the transition structure, or they may lead to misleading conclusions about the complexity of the underlying process. 

Several approaches have addressed aspects of this problem, although a unified treatment remains challenging. For example, penalised likelihood methods can remove redundant regimes from an overfitted model \citep{Dupont2025}, but provide a point estimate of the number of regimes without quantifying the associated uncertainty. Bayesian approaches offer a natural framework to account for such uncertainty in model specification; however, they do not jointly address the selection of the latent-process structure and the number of regimes. For instance, \citet{Hadj2023} compare alternative dwell-time distributions through Bayes factors across separately fitted models, whereas \citet{Wang2023} employ spike-and-slab priors to select covariates in a nonhomogeneous HMM.

An alternative is provided by Bayesian nonparametric models, which avoid fixing the number of regimes through the use of Dirichlet process priors \citep{Ferguson1973}. These priors underpin infinite-state HMMs \citep{Beal2001,Teh2006,Fox2011} and HSMMs \citep{Johnson2012,huggins2014}, with applications to animal movement as well \citep{Mastrantonio2022b,Cortese2027}. Nevertheless, existing formulations typically rely on homogeneous transition probabilities, in which covariates do not enter directly through regression structures for dwell-time and regime transitions. Dependent Dirichlet processes provide a way to introduce covariates into the stick-breaking representation \citep{Sethuraman1994} through different link functions \citep{Dunson2008,Rodriguez2011,Ren2011}, but they induce an ordering among the regimes, since earlier components receive larger prior mass and the covariate effects associated with each regime depend on the preceding components. Such asymmetry is undesirable when regimes have no natural ordering. Moreover, extending the NH-HSMM transition structure to infinitely many regimes raises an additional difficulty. In particular, the multinomial logit probabilities involve a denominator given by a sum of infinitely many positive terms, which diverges almost surely when regime-specific coefficients are exchangeable a priori, therefore making the resulting transition probabilities not well defined.

In this work, we develop a Bayesian formulation of the NH-HSMM that jointly addresses the selection of the latent-process specification and the number of regimes by combining two complementary contributions. First, we assign horseshoe priors \citep{Carvalho2010, mingione2021measuring} to the dwell-time and covariate coefficients, allowing irrelevant effects to be shrunk towards zero while retaining flexibility through coefficient-specific local scales. This enables different regimes to follow different latent-process specifications, ranging from homogeneous to nonhomogeneous HMMs and HSMMs. Since the horseshoe does not set any coefficient exactly to zero, the selected sub-model is identified through a decision rule based on the Kullback--Leibler loss of removing each effect \citep{bernardo2002bayesian,dupuis2003variable}, which we apply to the whole latent process and to each regime, together with the posterior probability of each decision. Second, we treat the number of regimes as random through a mixture-of-finite-mixtures prior \citep{Richardson1996,Deb:etal:15,miller2018}. Unlike infinite-state constructions, this approach retains a finite number of regimes and ensures that the multinomial logit transition probabilities remain well defined. Following \citet{Frühwirth2021, argiento2022, Colombi2025}, we distinguish between the number of active regimes in the mixture and the number of regimes occupied by the latent path. This distinction allows us to explore uncertainty about the number of regimes without requiring trans-dimensional moves. 

Posterior inference is performed through a Markov chain Monte Carlo (MCMC) algorithm that directly samples the latent path, thereby avoiding the need to truncate the dwell-time distribution at a prespecified maximum duration. This contrasts with the augmented-state representations commonly used in expectation-maximisation algorithms for fitting HSMMs, which typically approximate the dwell-time distribution through a geometric tail beyond a maximum duration \citep{Langrock2011}.

The proposed methodology is motivated by the analysis of a red fox GPS trajectory, characterised by alternating resting periods and active bouts following a marked daily cycle \citep{Porteus2023}. This application provides the basis for the simulation study, which is designed around the movement patterns observed in the case study. Accordingly, we adopt the step and turn with an attractive point (STAP) emission distribution of \citet{Mastrantonio2022a}, which accommodates different movement mechanisms across regimes, including biased random walks (BRWs), in which the animal tends to move towards a centre of attraction \citep{Dunn1977,Blackwell1997} such as its home range \citep{christ2008}, correlated random walks (CRWs), in which it tends to maintain its previous direction \citep{Jonsen2005}, and their combination, known as biased and correlated random walks (BCRWs) \citep{Coding2008,Fortin2005,mcclintock2012}.

The paper is organised as follows. Section~\ref{sec:model} describes the NH-HSMM, Section~\ref{sec:proposal} presents the two contributions and the emission distribution, Section~\ref{sec:inference} the posterior inference, Section~\ref{sec:simulation} the simulation study and Section~\ref{sec:realdata} the application to the red fox data, while Section~\ref{sec:discussion} concludes.

\section{Methods}
\label{sec:model}
\subsection{The nonhomogeneous hidden semi-Markov model}
\label{sec:latent}
Let $\bm{y}_t = (y_{t,1}, \dots, y_{t,d})^\top \in \mathcal{D}$ be a $d$-dimensional vector that takes values in a generic space $\mathcal{D}$, observed at equally spaced times $t = 1, \ldots, T$. 
As in standard mixture-based models, we assume that at each time there exists a discrete latent variable $u_t \in \{ 1,\dots,K\}$, the \emph{regime}, 
that indexes the parameters of the distribution generating $\bm{y}_t$, and we allow this distribution to depend also on the previously observed values. In the standard HMM the sequence $\bm{u}= \{u_t\}_{t=1}^T$ is a homogeneous Markov chain, implying that the time spent in a regime before leaving it, called \emph{dwell-time} or \emph{sojourn-time}, follows a geometric distribution and does not let the transition probabilities adapt to changes in the surrounding conditions. We denote by $d_t$ the elapsed dwell-time, defined as the number of consecutive time points spent in regime $u_{t-1}$ before time $t-1$, so that $d_t = 0$ when $u_{t-1} \neq u_{t-2}$. The general formulation is
\begin{equation}\label{eq:model}
\begin{aligned}
  \bm{y}_{t} \mid \bm{y}_{< t}, u_t &\sim F(\bm{\theta}_{u_{t}}, \bm{y}_{< t}), &&\qquad t = 1, \dots, T, \\[2pt]
  u_t \mid \bm{u}_{< t} &\sim \mathrm{Discrete}\!\left( \bm{\gamma}_{t,u_{t-1}}(K) \right), &&\qquad t = 1, \dots, T, \\[2pt]
  \gamma_{t,h,h'}(K) &=
  \begin{cases}
    1 - q_{t,h}, & h' = h, \\[2pt]
    q_{t,h} \, \omega_{t,h,h'}(K), & h' \neq h,
  \end{cases} &&\qquad h, h' \in \{1, \dots, K\},
\end{aligned}
\end{equation}
where $F(\bm{\theta}, \bm{y}_{<t})$ denotes a generic distribution on $\mathcal{D}$, indexed by the parameter vector $\bm{\theta}$ and possibly depending on the past observations $\bm{y}_{<t}$.
In \eqref{eq:model}, we account for left-censoring by allowing the process to start before the observation window. Specifically, we introduce $\bm{y}_0$ to denote the value prior to the first observation, and $u_0$ to indicate the regime occupied at that time, with its associated dwell-time $d_1$. Accordingly, $\bm{y}_{<t} = (\bm{y}_{0}, \bm{y}_{1}, \bm{y}_{2}, \dots, \bm{y}_{t-1})^\top$ collects the previously observed values, and $\bm{\theta}_h$ is the vector of parameters of $F$ under regime $h$.
Similarly, the vector $\bm{u}_{<t} = (u_0, u_1, \dots, u_{t-1})^\top$ collects the previous regimes and $\bm{\gamma}_{t,h}(K) = (\gamma_{t,h,1}(K), \ldots, \gamma_{t,h,K}(K))$ is the vector of transition probabilities from regime $h$ at time $t$, so that $u_t$ is drawn from the vector associated with the regime occupied at time $t-1$.
Conditioning on the whole $\bm{u}_{<t}$ allows $\bm{\gamma}_{t,h}$ to depend on the history of the chain, while the index $t$ denotes the dependence on the exogenous covariates at time $t$ and, through $d_t$, on the history of the chain. We write the dependence on the number of regimes $K$ explicitly, although it is not needed when $K$ is fixed, because $K$ is random in the model of Section~\ref{sec:proposal}. When no confusion arises, we omit the argument $K$. 
The decomposition of $\gamma_{t,h,h'}$ in \eqref{eq:model} is quite general, since any vector of transition probabilities can be written in this form, uniquely when $\gamma_{t,h,h} < 1$, with $q_{t,h} = 1 - \gamma_{t,h,h}$ and $\omega_{t,h,h'} = \gamma_{t,h,h'}/q_{t,h}$. In survival analysis, $q_{t,h}$ is known as the \emph{hazard}, that is, the probability of leaving regime $h$ at time $t$ given that the chain has not left it before, while $\omega_{t,h,h'}$ is the probability of moving to regime $h'$ given that the chain leaves regime $h$ at time $t$; we call it the \emph{switching probability}. When $K = 1$, the chain has no other regime to move to, so the probabilities $\omega_{t,h,h'}$ are not defined and we set $\gamma_{t,1,1}(1) = 1$, which keeps the chain in its single regime.

The model in \eqref{eq:model} leaves $q_{t,h}$ and $\omega_{t,h,h'}$ unspecified. Building upon the specification by \citet{lagona2024}, we use the complementary log-log as link function for the hazard model, which is the canonical link
resulting from the specification of a Gompertz-type hazard in discrete time. The probability of leaving a regime is therefore modelled as a function of the elapsed dwell-time and of exogenous covariates, while the switching probabilities only depend on exogenous covariates. This choice yields the following hazard:
\begin{equation}\label{eq:hazard}
  q_{t,h} = 1 - \exp\!\left\{ -\exp\!\left(\psi_{h}\,(d_t + 0.5) + \beta_{h,0} +  \sum_{l=1}^{p_{q}} x_{t,l}\,\beta_{h,l} \right) \right\},
\end{equation}
where $\bm{x}_t = (x_{t,1}, \dots, x_{t,p_{q}})^\top$ is a vector of $p_{q}$ exogenous covariates, $\beta_{h,0}$ is an intercept, $\psi_{h}$ is the effect of the elapsed dwell-time and $\bm{\beta}_{h} = (\beta_{h,1}, \dots, \beta_{h,p_{q}})^\top$ is the vector of covariate coefficients of regime $h$. Note that adding $0.5$ to the elapsed dwell-time results from a midpoint approximation of the integrated continuous-time hazard model over each unit time interval.

The switching probabilities are instead defined through a multinomial logit as
\begin{equation}\label{eq:omega}
  \omega_{t,h,h'}(K) =
  \frac{\exp\!\left( \alpha_{h,h',0} + \sum_{r=1}^{p_{\omega}} z_{t,r}\,\alpha_{h,h',r} \right)}
       {\sum_{k = 1,  k \neq h}^K \exp\!\left( \alpha_{h,k,0} + \sum_{r'=1}^{p_{\omega}} z_{t,r'}\,\alpha_{h,k,r'} \right)},
  \qquad h' \neq h,
\end{equation}
where $\bm{z}_t = (z_{t,1}, \dots, z_{t,p_{\omega}})^\top$ is a vector of $p_{\omega}$ exogenous covariates, which may differ from $\bm{x}_t$, $\alpha_{h,h',0}$ is an intercept and $\bm{\alpha}_{h,h'} = ( \alpha_{h,h',1}, \dots, \alpha_{h,h',p_{\omega}})^\top$  is the vector of covariate coefficients for the transition from $h$ to $h'$. We call NH-HSMM the model in \eqref{eq:model} with hazard \eqref{eq:hazard} and switching probabilities \eqref{eq:omega}.

\begin{table}[t]
\centering
\caption{Sub-models of the NH-HSMM obtained from \eqref{eq:hazard} and \eqref{eq:omega}, from the most general to the simplest. A check mark indicates that the corresponding coefficients are free and a blank that they are set to zero, namely $\psi_{h}$ for the dwell-time in the hazard, $\bm{\beta}_{h}$ for the covariates in the hazard and $\bm{\alpha}_{h,h'}$ for the covariates in the switching probabilities. The upper block collects the sub-models with covariate-dependent switching probabilities and the lower block those with constant switching probabilities. The acronyms are those used in the rest of the paper.}
\label{tab:submodels}
\begin{adjustbox}{max width=\columnwidth}
\begin{tabular}{cccll}
\toprule
Dwell in hazard & Cov.\ in hazard & Cov.\ in transitions & Resulting model & Acronym \\
\midrule
\multicolumn{5}{l}{\emph{Covariate-dependent switching probabilities}} \\
\checkmark & \checkmark & \checkmark & Nonhomogeneous HSMM                              & NH-HSMM \\
\checkmark &            & \checkmark & HSMM with nonhomogeneous transition probabilities & -- \\
           & \checkmark & \checkmark & Nonhomogeneous HMM                               & NH-HMM \\
           &            & \checkmark & HMM with nonhomogeneous transition probabilities  & -- \\
\midrule
\multicolumn{5}{l}{\emph{Constant switching probabilities}} \\
\checkmark & \checkmark &            & HSMM with nonhomogeneous hazard                  & -- \\
\checkmark &            &            & Homogeneous HSMM                                 & HSMM \\
           & \checkmark &            & HMM with nonhomogeneous hazard                   & -- \\
           &            &            & Homogeneous HMM                                  & HMM \\
\bottomrule
\end{tabular}
\end{adjustbox}
\end{table}
Table~\ref{tab:submodels} summarises all the possible model specifications that may result from this general formulation by setting blocks of coefficients to zero. For instance, with all the coefficients free, the elapsed dwell-time and the covariates determine when the chain leaves regime $h$, and the covariates also determine where it moves, yielding the full NH-HSMM. Setting $\bm{\alpha}_{h,h'} = \bm{0}$ for all $h' \neq h$ makes the switching probabilities constant, $\omega_{t,h,h'} = \omega_{h,h'}$, so that the covariates only change when the chain leaves regime $h$, which gives the HSMM with nonhomogeneous hazard. Setting instead $\bm{\beta}_h = \bm{0}$, the covariates only act on the destination, which gives the HSMM with nonhomogeneous transition probabilities, and setting both to zero gives the homogeneous HSMM, in which the dwell-time is not geometric but does not depend on the covariates. Finally, setting $\psi_h = 0$ removes the dependence of the hazard on elapsed dwell-time. Within regime $h$, the resulting model is an NH-HMM when covariate effects are retained, and a standard HMM when they are excluded.

Note that the coefficients in \eqref{eq:omega} are identified only up to an additive vector for each origin regime, since adding the same constant to all $\alpha_{h,h',0}$ and the same vector to all $\bm{\alpha}_{h,h'}$ with $h' \neq h$ leaves the switching probabilities unchanged. The usual solution would fix the coefficients of one destination regime to zero, but this would give that regime a role different from the others and make the definition of the prior problematic, since the labels of the regimes carry no information. We instead leave them unconstrained, as in the logistic-normal formulation of \citet{Mastrantonio2019}, since all coefficients receive proper priors in Section~\ref{sec:proposal} and the posterior is therefore proper, and we base inference on the differences between coefficients that share the same origin regime, which are identified. Finally, the information available on $\bm{\alpha}_{h,h'}$ is intrinsically smaller than the one on the coefficients of the hazard, because the hazard contributes to the likelihood at every time, whether the chain stays in a regime or leaves it, while $\bm{\alpha}_{h,h'}$ enters only at the transitions from $h$ to $h'$.

\section{The proposed hierarchical model}
\label{sec:proposal}
The NH-HSMM introduced in Section~\ref{sec:model} requires both the number of regimes and the latent-process specification (see Table~\ref{tab:submodels}) to be fixed a priori. In this section, we illustrate a unified Bayesian framework that allows the data to determine them jointly, by treating the number of regimes as unknown and assigning shrinkage priors to the latent-process coefficients to identify and remove irrelevant effects. Our proposed model is
\begin{equation}\label{eq:full_model}
\begin{aligned}
\bm{y}_t \mid \bm{y}_{<t}, u_t, \bm{\theta}_{u_t} &\sim F\big(\bm{\theta}_{u_t}, \bm{y}_{<t}\big), & t &= 1, \dots, T,\\
u_t \mid \bm{u}_{<t}, K, \bm{\Omega} &\sim \mathrm{Discrete}\big(\bm{\gamma}_{t,u_{t-1}}(K)\big), & u_t &\in \{1, \dots, K\},\\
K &\sim P_K(\cdot), & K &\in \{1, \dots, M\},\\
\bm{\theta}_h &\sim G(\cdot), & h &= 1, \dots, M,\\
\psi_h \mid \lambda_{\psi,h}, \xi_1 &\sim \mathcal{N}\big(0, \lambda_{\psi,h}^2\xi_1^2\big), & h &= 1, \dots, M,\\
\beta_{h,l} \mid \lambda_{\beta,h,l}, \xi_2 &\sim \mathcal{N}\big(0, \lambda_{\beta,h,l}^2\xi_2^2\big), & l &= 1, \dots, p_q,\\
\alpha_{h,h',r} \mid \lambda_{\alpha,h,r}, \xi_2 &\sim \mathcal{N}\big(0, \lambda_{\alpha,h,r}^2\xi_2^2\big), & h' &\neq h, \ r = 1, \dots, p_{\omega},\\
\lambda_{\psi,h}, \lambda_{\beta,h,l}, \lambda_{\alpha,h,r}, \xi_1, \xi_2 &\sim \mathcal{C}^+(0,1), & &
\end{aligned}
\end{equation}
where $\bm{\gamma}_{t,u_{t-1}}(K)$ is defined by \eqref{eq:model}, \eqref{eq:hazard} and \eqref{eq:omega}, $\bm{\Omega} = \{\beta_{h,0}, \psi_h, \bm{\beta}_h, \alpha_{h,h',0}, \bm{\alpha}_{h,h'}\}_{h,h'=1}^{M}$ collects the coefficients of the latent process, $G$ is the prior of the emission parameters and $\mathcal{C}^+(0,1)$ denotes the standard half-Cauchy distribution. The regime $u_t$ takes values only in the first $K$ regimes, so that only the coefficients with $h, h' \le K$ enter $\bm{\gamma}_{t,u_{t-1}}(K)$, while the parameters are defined for all the $M$ regimes, as discussed in Section~\ref{sec:random_K}. The model is completed by independent priors on the coefficients that do not take part in model selection, namely $\beta_{h,0} \sim \mathcal{N}(0, \sigma^2_{\beta})$ and $\alpha_{h,h',0} \sim \mathcal{N}(0, \sigma^2_{\alpha})$, and by the priors of the starting quantities introduced in Section~\ref{sec:latent}, namely a uniform prior on the active regimes for $u_0$ and a geometric prior with success probability $1/2$ for the corresponding elapsed dwell-time $d_1$.

\subsection{Random number of regimes}
\label{sec:random_K}
Rather than fixing the number of regimes in advance, we treat it as an unknown quantity and assign it a prior distribution $P_K(\cdot)$. This allows the number of regimes to be inferred jointly with the other model parameters, within a mixture-of-finite-mixtures framework \citep{Richardson1996,Deb:etal:15,miller2018}, without relying on information criteria such as AIC or BIC that compare separately fitted models. In this work $P_K$ is geometric with success probability $1/2$, truncated to $\{1,\dots,M\}$. Restricting $u_t$ to the first $K$ regimes involves no loss of generality, because every regime has the same prior and the joint prior is therefore invariant to permutations of the labels. Defining the parameters for all the $M$ regimes also keeps the dimension of the model fixed, since given $K$ the parameters that involve a regime $h > K$ do not enter the likelihood and follow their prior distribution, and this allows $K$ to change during the MCMC without trans-dimensional moves, as in the product-space approach of \citet{Carlin1995}.
Even if a given $K$ is selected, the latent path does not need to visit all the $K$ regimes, and we therefore call \emph{active} the $K$ regimes that the chain can visit and distinguish their number from the number $C \le K$ of \emph{occupied} regimes, which are those visited by the latent path in the observed series \citep{Frühwirth2021}. Only $C$ is directly comparable with the number of behaviours in the data, but all the $K$ active regimes enter the likelihood, since the denominator of \eqref{eq:omega}, which normalises the switching probabilities, is a sum over all of them at every transition. This normalising constant is therefore well defined only when $K$ is finite, which is why the number of regimes is random but bounded.

\subsection{Selection of the latent structure}
\label{sec:selection}
The shrinkage prior on the coefficients of the latent process selects the sub-model because, as shown in Section~\ref{sec:latent}, setting $\psi_h$, $\bm{\beta}_h$ or $\bm{\alpha}_{h,h'}$ to zero recovers the specifications of Table~\ref{tab:submodels}. In \eqref{eq:full_model} we use the global-local horseshoe prior \citep{Carvalho2010}, in which each coefficient is normal with a variance given by the product of a local scale, specific to the coefficient, and of a global scale, shared by a group of coefficients. The half-Cauchy distribution of both scales puts a large mass near zero, where the irrelevant coefficients are shrunk, while its heavy tails leave the coefficients supported by the data almost unshrunk. We use two groups, with the global scale $\xi_1$ shared by all the dwell-time coefficients and the global scale $\xi_2$ shared by all the exogenous-covariate coefficients, in both the hazard and the switching probabilities.
A small $\xi_{1}$ therefore suppresses the dwell-time dependence uniformly across all regimes, driving the model towards first-order Markov dynamics, while a small $\xi_{2}$ discards the effect of exogenous covariates in both $q_{t,h}$ and $\omega_{t,h,h'}$ simultaneously and recovers time-homogeneous dynamics. The local scales, instead, act at the level of the single regime: $\lambda_{\psi,h}$ allows some regimes to be semi-Markovian while the others are Markovian, and $\lambda_{\beta,h,l}$ and $\lambda_{\alpha,h,r}$ act on the pair formed by the regime $h$ and a single covariate, so that a covariate can be switched off in one regime while remaining active in another. The local scale $\lambda_{\alpha,h,r}$ does not depend on the destination $h'$, so that the covariate $r$ is retained or switched off for all the transitions out of regime $h$ together, which is consistent with the identification of $\bm{\alpha}_{h,h'}$ only up to an additive vector shared by the destinations (Section~\ref{sec:latent}). This lets the model reach configurations that accommodate the coexistence of regimes with distinct dynamics, providing a flexibility that standard information criteria cannot match due to the size of the space of models. For instance, the HSMM with nonhomogeneous hazard of Table~\ref{tab:submodels} corresponds to the case in which $\xi_{1}$ retains the dwell-time effect, $\xi_{2}$ and the local scales $\lambda_{\beta,h,l}$ retain the exogenous covariates in the hazard, while the local scales $\lambda_{\alpha,h,r}$ fully shrink them in the switching probabilities.

Under the horseshoe prior no coefficient is exactly zero a posteriori, so whether an effect is present must be decided by a criterion based on its posterior, which we define through the Kullback--Leibler loss of its removal. We call \emph{component} any set $c$ of coefficients of a regime that receive a horseshoe prior, either a group, such as all the dwell-time or all the covariate coefficients, or a single coefficient, and we measure its relevance by the change that its removal produces in the transition probabilities. We write $\gamma^{(-c)}_{t,h,h'}$ for the transition probabilities computed with the coefficients of $c$ set to zero and all the other coefficients unchanged; the loss of removing $c$ from regime $h$ is the Kullback--Leibler divergence \citep{kullback1951information} accumulated over the transitions out of $h$,
\begin{equation}
L_h(c) = \sum_{t:\,u_{t-1}=h}\ \sum_{h'=1}^{K} \gamma_{t,h,h'}\log\frac{\gamma_{t,h,h'}}{\gamma^{(-c)}_{t,h,h'}}
= \sum_{t:\,u_{t-1}=h} \mathbb{E}\left[\log\frac{\gamma_{t,h,u_t}}{\gamma^{(-c)}_{t,h,u_t}}\ \middle|\ \bm{u}_{<t}\right],
\label{eq:kl_loss}
\end{equation}
where the expectation is taken over $u_t$ under the full model. The loss is therefore the expected log-likelihood ratio of the transitions out of $h$ between the model with and without $c$, and it is zero only if the two sets of transition probabilities coincide. Since $\gamma_{t,h,h} = 1-q_{t,h}$ and $\gamma_{t,h,h'} = q_{t,h}\,\omega_{t,h,h'}$ for $h' \neq h$, the loss splits into a term on the hazard and a term on the switching probabilities, $L_h(c) = L^{q}_h(c) + L^{\omega}_h(c)$, with
\begin{equation}
\begin{aligned}
L^{q}_h(c) &= \sum_{t:\,u_{t-1}=h} \left[(1-q_{t,h})\log\frac{1-q_{t,h}}{1-q^{(-c)}_{t,h}} + q_{t,h}\log\frac{q_{t,h}}{q^{(-c)}_{t,h}}\right],\\
L^{\omega}_h(c) &= \sum_{t:\,u_{t-1}=h} q_{t,h} \sum_{h' \neq h} \omega_{t,h,h'}\log\frac{\omega_{t,h,h'}}{\omega^{(-c)}_{t,h,h'}},
\end{aligned}
\label{eq:kl_split}
\end{equation}
where the first term compares the probabilities of leaving $h$ with and without $c$, and the second compares the probabilities of the destinations given that the chain leaves $h$, weighted by $q_{t,h}$ because the destination matters only when the chain actually leaves the regime. Removing a coefficient of the hazard leaves the switching probabilities unchanged, so that $L^{\omega}_h(c) = 0$, and removing a coefficient of the switching probabilities leaves the hazard unchanged, so that $L^{q}_h(c) = 0$. Since every transition leaves exactly one regime, the loss of removing $c$ from the whole model is the sum of~\eqref{eq:kl_loss} over the regimes, which we divide by the number $\hat{C}$ of regimes of the point estimate of the latent path, obtained by minimising the posterior expected variation of information \citep{Wade2018},
\begin{equation}
\bar L(c) = \frac{1}{\hat{C}}\sum_{h=1}^{\hat{C}} L_h(c),
\label{eq:kl_model}
\end{equation}
so that it is a loss per regime and can be compared with the same threshold.

A component is relevant when its loss exceeds both an evidence threshold $\log R$, so that the full model is expected to make the transitions at least $R$ times more likely \citep{bernardo2002bayesian}, and a share $\varepsilon$ of the loss $L(0)$ of removing all the coefficients with a horseshoe prior \citep{dupuis2003variable}, which prevents negligible effects from being declared relevant in long series, where the loss grows with the number of transitions. Since the losses depend on the unknown coefficients, latent path and dwell-times, we compute them in every posterior draw and declare $c$ relevant if
\begin{equation}
\Pr\big(L(c)\ \ge\ \max\{\log R,\ \varepsilon\,L(0)\}\mid \text{data}\big)\ \ge\ \tfrac12,
\label{eq:kl_rule}
\end{equation}
where $L$ stands for $\bar L$ in~\eqref{eq:kl_model} at the level of the whole model and for $L_h$ in~\eqref{eq:kl_loss} at the level of regime $h$. Denoting by $p(c)$ the probability in~\eqref{eq:kl_rule}, the component $c$ is relevant when $p(c) \ge \tfrac12$, or, equivalently, when the posterior median of $L(c) - \max\{\log R,\ \varepsilon\,L(0)\}$ is non-negative. Besides giving the decision, $p(c)$ is a continuous measure of how confident it is, since values close to $0$ or $1$ indicate that the posterior clearly supports the decision, while values close to $\tfrac12$ indicate a borderline one, and we therefore report it together with the decisions. In practice, in each posterior draw $s = 1, \dots, S$ we compute the losses and the decision $\kappa^{(s)}(c) = \mathds{1}\big\{L^{(s)}(c) \ge \max\{\log R,\ \varepsilon\,L^{(s)}(0)\}\big\}$, and estimate $p(c)$ by the share of draws in which $\kappa^{(s)}(c) = 1$. Following \citet{bernardo2011integrated}, who suggests $\log 10$, $\log 100$ and $\log 1000$ as conventional thresholds, we set $R=100$, which corresponds to strong evidence, while $\varepsilon=0.05$ follows the tolerance of $5\%$ of the gap between the full and the empty model used for the selection of sub-models by \citet{piironen2017comparison}. We rely on the posterior median rather than on the posterior mean of the loss, which is the criterion of \citet{bernardo2002bayesian}, because the heavy tails of the horseshoe make the mean depend on the few draws far from zero, even when a coefficient has collapsed in most of the posterior.

\subsection{Emission distribution for animal movement}
\label{sec:emission distribution}
In the simulation study and in the application to GPS tracking data, the distribution $F$ in \eqref{eq:model} is the step and turn with an attractive point (STAP) distribution of \citet{Mastrantonio2022a}. In tracking data we observe at each time $t$ the two coordinates $\bm{s}_t = (s_{t,1}, s_{t,2})^\top$ of the position of the animal, and we describe how the animal moves through space through the displacement $\bm{y}_t = \bm{s}_{t+1} - \bm{s}_t$, which is the variable we model, namely, given the prior location $\bm{s}_0$, the position at time $t$ is $\bm{s}_t = \bm{s}_0 + \sum_{i=0}^{t-1} \bm{y}_i$.
Changes of behaviour are represented by the regime $u_t$, while the emission distribution describes the movement within each regime. The STAP distribution is 
\begin{equation}\label{eq:stap_dist}
\begin{aligned}
\bm{y}_t \mid \bm{y}_{<t}, u_t &\sim \mathcal{N}\left(\bm{M}_{t,u_t}, \bm{V}_{t,u_t}\right), \\[2pt]
\bm{M}_{t,h} &= (1 - \rho_h)\, \tau_h (\bm{\mu}_h - \bm{s}_t) + \rho_h R(\phi_{t-1}) \bm{\eta}_h, \\[2pt]
\bm{V}_{t,h} &= R(\rho_h \phi_{t-1})\, \bm{\Sigma}_h\, R^{\top}(\rho_h \phi_{t-1}), \\[2pt]
\phi_{t-1} &= \operatorname{atan}^*(y_{t-1,2}, y_{t-1,1}),
\end{aligned}
\end{equation}
where $R(\phi)$ is the matrix of the anticlockwise rotation by the angle $\phi$ and $\operatorname{atan}^*$ is the two-argument arctangent, so that $\phi_{t-1}$ is the direction of the previous displacement $\bm{y}_{t-1}$. The mean and the covariance therefore depend on $\bm{y}_{<t}$ through $\bm{s}_t$ and $\phi_{t-1}$.
The regime-specific parameters are collected in $\bm{\theta}_h=(\bm{\mu}_h,\tau_h,\bm{\eta}_h,\rho_h,\bm{\Sigma}_h)$, where $\bm{\mu}_h \in \mathbb{R}^2$, $\tau_h \in (0,1)$, $\bm{\eta}_h \in \mathbb{R}^2$, $\rho_h\in[0,1]$ and $\bm{\Sigma}_h$ is a positive definite covariance matrix. The STAP combines two features that characterise animal movement, namely the attraction towards the location $\bm{\mu}_h$ with strength $\tau_h$, as in a biased random walk (BRW), and the directional persistence described by the displacement $\bm{\eta}_h$ relative to the previous heading, as in a correlated random walk (CRW), while $\rho_h$ balances the two. In particular, $\rho_h=0$ corresponds to a pure BRW, whereas $\rho_h=1$ corresponds to a pure CRW, with intermediate values describing combinations of the two behaviours.
When $\rho_h = 0$ the expected displacement $\bm{s}_{t+1} - \bm{s}_t$ is $\tau_h(\bm{\mu}_h - \bm{s}_t)$, so the animal is pulled towards $\bm{\mu}_h$ by the fraction $\tau_h$ of its current distance from it, as when it returns to a den or to a feeding site. When $\rho_h = 1$ the expected displacement is $R(\phi_{t-1})\bm{\eta}_h$, so the animal keeps moving with a constant displacement relative to its previous heading and follows approximately straight or regularly curving paths, independently of any fixed point in space. Intermediate values of $\rho_h$ let the two behaviours coexist, and since $\rho_h$ is regime-specific the same model can describe some regimes as purely attraction-driven, others as purely persistence-driven and others as a combination of the two. When the movement within a regime is negligible, the expected displacement is close to zero under both pure forms, which then differ only in the orientation of $\bm{V}_{t,h}$ and become hard to distinguish.

We assign independent priors to the emission parameters of each regime, namely
\begin{equation}\label{eq:rho_prior}
\rho_h \sim \pi_0\delta_0 + \pi_1\delta_1 + (1-\pi_0-\pi_1)\,\mathrm{U}(0,1),
\end{equation}
$\bm{\mu}_h \sim \mathcal{N}(\bm{0}, \sigma^2_{\mu}\mathbf{I})$, $\bm{\eta}_h \sim \mathcal{N}(\bm{0}, \sigma^2_{\eta}\mathbf{I})$, $\tau_h \sim \mathrm{U}(0,1)$ and $\bm{\Sigma}_h \sim \mathcal{IW}(\nu, \bm{\Psi})$, while the direction $\phi_0$ of $\bm{y}_0 = \bm{s}_1 - \bm{s}_0$ receives a uniform prior on $[-\pi, \pi)$, as it is the only feature of the prior location $\bm{s}_0$ that enters the likelihood, through $\bm{M}_{1,h}$ and $\bm{V}_{1,h}$ in \eqref{eq:stap_dist}. The prior of $\rho_h$ plays for the emission distribution the same role as the horseshoe for the latent process, since the STAP reduces to a pure BRW when $\rho_h = 0$ and to a pure CRW when $\rho_h = 1$, and setting $\pi_0 = \pi_1 = 1/3$ makes the two pure behaviours and their combinations equally likely a priori. When $\rho_h = 0$ the persistent displacement $\bm{\eta}_h$ does not enter the likelihood, and when $\rho_h = 1$ the same holds for $\bm{\mu}_h$ and $\tau_h$, so that these parameters follow their prior distribution, as the parameters of the regimes with $h > K$.

\section{Implementation details}
\label{sec:inference}

Posterior inference is based on an MCMC algorithm that updates the latent path directly, without the expanded-state approximation of \citet{Langrock2011}, so that the dwell-time distribution does not need to be truncated. Given the latent path, the full conditionals of $\bm{\mu}_h$, $\bm{\eta}_h$, $\tau_h$ and $\bm{\Sigma}_h$ are available in closed form, as in \citet{Mastrantonio2022a}, while the coefficients of the hazard are updated through elliptical slice sampling \citep{murray2010}. The coefficients of the switching probabilities are updated through the P\'olya-Gamma data augmentation of \citet{polson2013}, followed by an elliptical slice sampling step on all the coefficients of the switching probabilities of each origin regime. We update the horseshoe scales through the auxiliary-variable representation of \citet{makalic2015} within a partially collapsed Gibbs sampler \citep{VanDyk2008}, integrating out coefficients that receive no information from the data when the scales are drawn, which improves mixing. Missing locations and covariates, when present, are treated as unknown quantities and updated through Metropolis steps, the former with a Gaussian random walk and the latter with a random walk on the values observed for the same covariate, so that the uncertainty on them is propagated to all the other parameters. We describe below the steps that are specific to our model, namely the update of the latent path, the moves that change the number of active regimes and the update of $\rho_h$. The full conditional distributions and the tuning constants of all the steps are given in Appendix~\ref{app:mcmc}.

The full conditional distribution of $u_t$ given the $K$ active regimes is available in closed form, but its evaluation requires accounting for all quantities affected by its value. In particular, changing $u_t$ modifies the emission of $\bm{y}_t$, the transition from $u_{t-1}$ and all the subsequent transition probabilities until the chain leaves the regime occupied at time $t+1$. The full conditional is therefore proportional to the product of these terms, with the corresponding dwell-times recomputed for each candidate value of $u_t$. The regimes update sequentially for $t = 1, \dots, T$, analogously to model dynamics, where the dwell-time increases by one at each time step spent in the same regime. We therefore update the regimes one at a time. This point-wise sampling strategy can arguably suffer from poor mixing when the regimes are persistent, since a long sojourn can only be relabelled one time point at a time, although this was not a limitation in either the simulation study or the application. In hidden Markov models the regime path is usually sampled jointly through the forward-backward recursions \citep{Chib1996,Scott2002}, which are also available for semi-Markov models \citep{Guédon2003} and have been used to sample their latent path by \citet{Johnson2012}. These recursions do not apply directly to our model, because the elapsed dwell-time enters the hazard as a covariate and therefore determines the transition probabilities at every time, so that the regime alone no longer summarises the past and the recursions would have to track the elapsed dwell-time as well, which in practice requires truncating it, as in \citet{Langrock2011}. The full conditional distribution of $u_0$ is obtained in the same way, and $d_1$ is updated through a Metropolis step with a random walk of unit increments on the non-negative integers, reflected at zero.

Since $K$ takes values in $\{1,\dots,M\}$ and the parameters are always defined for all the $M$ regimes, the number of active regimes can change without changing the dimension of the parameter space, as in the product-space approach of \citet{Carlin1995}. We sample $K$ through two Metropolis-Hastings moves that either create void regimes or build them from the existing ones. The first approach is a birth-and-death move, in the spirit of the moves on empty components of \citet{Richardson1996}, which activates an inactive regime or deactivates an active regime that is not occupied, and therefore changes $K$ without changing the latent path. Although an empty regime generates no observations, it still contributes to the denominator of \eqref{eq:omega} at every exit from an occupied regime, with its intercepts determining the share of transition probability allocated to it at the expense of the other destinations. In a birth, for every origin regime, the exponentiated intercept of an occupied \emph{donor} regime is shared with a new regime, the \emph{receiver}, leaving their total unchanged, so that the denominator of~\eqref{eq:omega} does not change. The sharing factor is drawn from a beta distribution that leaves a smaller share to the receiver the more transitions have been observed towards the donor, so that these transitions are disturbed as little as possible. A death merges the two intercepts back, and the Jacobian of this transformation enters the acceptance probability, as in the reversible jump algorithm of \citet{Green1995}.

The second is a split-merge move, which actively changes the regimes occupied by the latent path. In a split, the active and occupied donor gives part of its sojourns to the  receiver chosen among the inactive regimes, which thereby becomes active. A merge does the opposite. A simple random division of the sojourns between these two states would be rejected, as receiver parameters are from the prior distribution. Therefore, following the nonconjugate split-merge procedure of \citet{Jain2007}, we preliminarily run a few restricted Gibbs scans, which update the parameters of the two regimes to reach a plausible division, called the launch state. A final scan from the launch state produces the proposal, and only this last scan enters the Metropolis-Hastings acceptance probability, together with the prior $P_K$, so that the move leaves the posterior distribution invariant.
 
Finally, a standard random walk would never reach the two atoms of the prior of $\rho_h$. We therefore propose a value from a uniform distribution centred on the current one, on an interval slightly extended beyond $[0,1]$, and we set the proposal to $0$ or $1$ when it falls below $0$ or above $1$, with a half-width adapted as in \citet{Andrieu2008}. The resulting proposal has positive mass at $0$ and $1$ and a density on $(0,1)$, and the acceptance probability is computed with respect to the same mixed measure as the prior. Since the adapted half-width can become small, each step is followed by a second one with a half-width drawn at random among a few fixed values.

\section{Simulation study} \label{sec:simulation}

In this section, we perform a simulation study to assess whether the model is able to retrieve the parameters used to simulate the data and whether it recovers the generating sub-model, both in the number of regimes and in the structure of the latent process.

We simulated $400$ trajectories of $T = 2\,000$ data points from four scenarios: the HMM, the NH-HMM, the HSMM and the NH-HSMM of Table~\ref{tab:submodels}, with $100$ datasets per scenario that share all the parameters and differ only in the random generation of the data. All datasets share the same emission distribution with $K = 4$ regimes; and each latent process is generated by setting to zero either the dwell-time coefficients $\psi_h$, and/or the covariate coefficients of $\bm{\beta}_h$ and $\bm{\alpha}_{h,h'}$ according to its definition. The exogenous covariate is drawn independently from a standard normal distribution at each time, and enters both hazard and switching probabilities, $\bm{z}_t = \bm{x}_t$. No observation or covariate is missing.

\begin{figure}[t]
    \centering
    \includegraphics[max width=\textwidth]{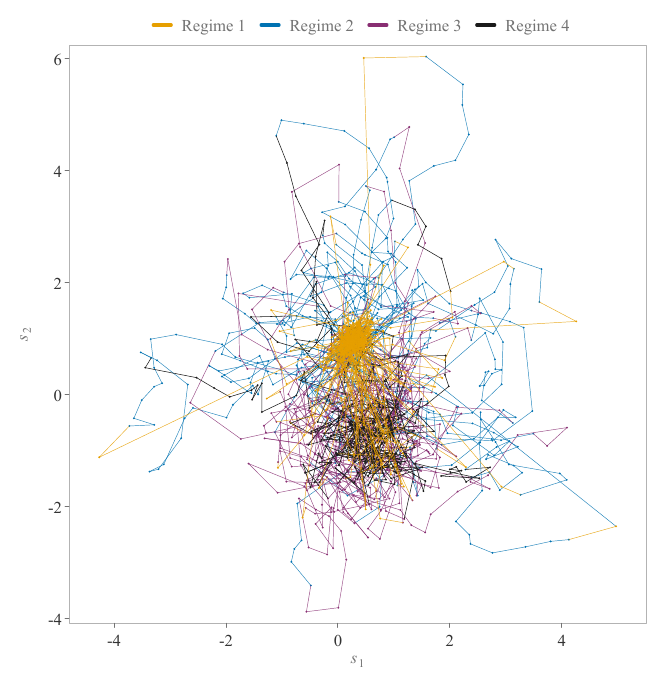}
    \caption{A simulated trajectory from the NH-HSMM scenario, with each displacement coloured by the regime that generated it.}
    \label{fig:traj-true}
\end{figure}

The emission parameters, reported in Table~\ref{tab:sim-emission}, give the four regimes distinct movement behaviours. Regime~1 is a pure BRW with strong attraction towards a fixed point, whereas Regime~2 is a pure CRW representing sustained directional travel. Regimes~3 and~4 are both BCRWs that combine attraction and persistence, with Regime~3 dominated by persistence and Regime~4 dominated by attraction, and an example of a simulated trajectory is shown in Figure~\ref{fig:traj-true}. The coefficients of the latent process are reported in Table~\ref{tab:sim-latent}, and when an effect is active its coefficients take the same values in every scenario. The dwell-time coefficients $\psi_h$ are positive, so that the hazard of leaving a regime increases with the time already spent in it, while $\bm{\beta}_h$ and $\bm{\alpha}_{h,h'}$ determine how the covariate affects when each regime is left and where the chain moves.

For each dataset we run two MCMC chains, each started from a number of active regimes drawn uniformly in $\{2,\dots,M\}$, for $200\,000$ iterations, of which the first $150\,000$ are discarded as burn-in, and we thin the rest by a factor of $50$, which leaves $1\,000$ posterior draws per chain, then concatenated to reach $2\,000$ draws per dataset. We set $M = 12$, while the hyperparameters of the priors in Sections~\ref{sec:proposal} and~\ref{sec:emission distribution} are $\sigma^2_{\mu} = \sigma^2_{\eta} = 100$, $\nu = 4$, $\bm{\Psi} = \mathbf{I}$, $\sigma^2_{\beta} = 25$ and $\sigma^2_{\alpha} = 9$.

\begin{table}[t]
  \caption{Generating values of the emission parameters. The variance matrix $\bm{\Sigma}_h$ is reported through its entries $(\sigma^2_{11,h},\sigma_{12,h},\sigma^2_{22,h})$, and a dash marks a parameter that does not enter the likelihood under a pure BRW ($\rho_h=0$) or a pure CRW ($\rho_h=1$).}
  \label{tab:sim-emission}
  \centering
  \begin{adjustbox}{max width=\columnwidth}
  \begin{tabular}{ll cc ccc}
    \toprule
    Regime & Type & $\rho_h$ & $\tau_h$ & $\bm{\mu}_h$ & $\bm{\eta}_h$ & $\bm{\Sigma}_h$ \\
    \midrule
    1 & BRW  & $0.00$ & $0.75$ & $(0.26,\ \phantom{-}0.97)$ & --                         & $(0.04,\ 0.02,\ 0.04)$ \\
    2 & CRW  & $1.00$ & --     & --                         & $(\phantom{-}0.241,\ 0.065)$ & $(0.10,\ 0.05,\ 0.10)$ \\
    3 & BCRW & $0.65$ & $0.55$ & $(0.00,\ -1.00)$           & $(\phantom{-}0.325,\ 0.563)$ & $(0.08,\ 0.04,\ 0.08)$ \\
    4 & BCRW & $0.35$ & $0.25$ & $(0.71,\ -0.71)$           & $(-0.212,\ 0.212)$           & $(0.06,\ 0.03,\ 0.06)$ \\
    \bottomrule
  \end{tabular}
  \end{adjustbox}
\end{table}

\begin{table}[t]
  \caption{Generating values of the coefficients of the latent process, set to zero when the corresponding effect is absent in the scenario. The last four columns report the pair $(\alpha_{h,h',0}, \alpha_{h,h',1})$ for each destination $h'$; since the switching probabilities are invariant to a common shift of the coefficients of an origin regime (Section~\ref{sec:latent}), one destination per origin has both coefficients equal to zero.}
  \label{tab:sim-latent}
  \centering
  \renewcommand{\arraystretch}{1.25}
  \begin{adjustbox}{max width=\columnwidth}
  \begin{tabular}{c ccc cccc}
    \toprule
    Regime & $\beta_{h,0}$ & $\psi_h$ & $\beta_{h,1}$
      & $(\alpha_{h,1,0},\alpha_{h,1,1})$ & $(\alpha_{h,2,0},\alpha_{h,2,1})$ & $(\alpha_{h,3,0},\alpha_{h,3,1})$ & $(\alpha_{h,4,0},\alpha_{h,4,1})$ \\
    \midrule
    1 & $-3$ & $0.20$ & $\phantom{-}1.0$ & --                     & $(\phantom{-}2.0,\phantom{-}1.0)$ & $(\phantom{-}2.5,-1.5)$ & $(\phantom{-}0.0,\phantom{-}0.0)$ \\
    2 & $-3$ & $0.10$ & $\phantom{-}0.5$ & $(0.0,\phantom{-}0.0)$ & --                                & $(\phantom{-}1.0,-2.0)$ & $(-1.5,\phantom{-}0.5)$ \\
    3 & $-4$ & $0.15$ & $-1.0$           & $(0.0,\phantom{-}0.0)$ & $(-2.5,\phantom{-}1.5)$           & --                      & $(-1.5,-0.5)$ \\
    4 & $-4$ & $0.05$ & $\phantom{-}1.5$ & $(0.0,\phantom{-}0.0)$ & $(-2.5,\phantom{-}1.0)$           & $(-3.5,-0.5)$           & -- \\
    \bottomrule
  \end{tabular}
  \end{adjustbox}
\end{table}

\subsection{Posterior processing and evaluation measures}
\label{sec:sim_measures}
For each dataset, the draws of the two chains are concatenated, and the latent path is determined by minimising the posterior expected variation of information (minVI) \citep{Wade2018}, whose number of groups $\hat{C}$ is our estimation of the number of occupied regimes. The groups of this partition are matched to the generating regimes through the Hungarian algorithm, and all the draws are then relabelled through the Equivalence Classes Representatives (ECR) algorithm \citep{Papastamoulis2010}, with the matched partition as pivot, so that the labels are consistent across draws. Convergence is assessed through the potential scale reduction factor $\hat{R}$ \citep{Gelman1992}, computed on the relabelled draws of the two chains.

For each scenario and family of parameters, we report the root mean squared error (RMSE) of the posterior mean, the empirical coverage of the $95\%$ credible intervals (CIs), the median length of the CIs with its $5\%$ and $95\%$ quantiles, the minimum effective sample size (ESS) \citep{Geyer1992} with its $5\%$ and $50\%$ quantiles, and the maximum of $\hat{R}$, over the $100$ datasets. The parameters that do not enter the likelihood in the generating process, namely $\bm{\mu}_2$ and $\tau_2$ for the CRW regime and $\bm{\eta}_1$ for the BRW regime, are excluded. The agreement between the minVI partition and the true allocation is measured by the adjusted Rand index (ARI) \citep{Hubert1985}.
To evaluate sub-model recovery, we apply the decision rule in Section~\ref{sec:selection} to the dwell-time and covariate components, for the whole model and for each regime, reporting the percentage of correct decisions, together with the median of the corresponding probabilities as an index of confidence.
\subsection{Results}
\label{sec:sim_results}

\begin{table}[p]
\centering
\caption{Accuracy and convergence of the posterior estimates over the regimes and the $100$ datasets of each scenario. $\dagger$ marks the coefficients set to zero in the generating process.}
\label{tab:diag}
\footnotesize
\renewcommand{\arraystretch}{0.93}
\begin{tabular}{l S[table-format=1.3] S[table-format=3.1] S[table-format=1.3]@{\ }l S[table-format=3.0]@{\ }l S[table-format=1.3]}
\toprule
 & & & \multicolumn{2}{c}{CI length} & \multicolumn{2}{c}{ESS} & \\
\cmidrule(lr){4-5}\cmidrule(lr){6-7}
Family & {RMSE} & {Cov.\ (\%)} & {median} & [Q05, Q95] & {min} & [Q05, Q50] & {$\hat{R}_{\max}$} \\
\midrule
\multicolumn{8}{l}{\emph{HMM}} \\
$\bm{\mu}$ & 0.093 & 95.7 & 0.172 & [0.046, 0.714] & 259 & [1576, 1961] & 1.014 \\
$\bm{\eta}$ & 0.086 & 97.0 & 0.098 & [0.057, 0.419] & 115 & [1142, 1892] & 1.026 \\
$\bm{\Sigma}$ & 0.008 & 92.6 & 0.015 & [0.009, 0.060] & 125 & [1400, 1944] & 1.015 \\
$\bm{\rho}$ & 0.041 & 96.2 & 0.053 & [0.000, 0.239] & 78 & [1493, 2000] & 1.037 \\
$\bm{\tau}$ & 0.036 & 96.7 & 0.115 & [0.056, 0.231] & 224 & [1268, 1960] & 1.010 \\
\addlinespace[3pt]
$\beta_{h,0}$ & 0.616 & 95.2 & 1.684 & [1.018, 4.984] & 203 & [739, 1620] & 1.015 \\
$\psi_h$\textsuperscript{$\dagger$} & 0.018 & 99.7 & 0.036 & [0.013, 0.141] & 224 & [821, 1647] & 1.010 \\
$\bm{\beta}_h$\textsuperscript{$\dagger$} & 0.138 & 100.0 & 0.810 & [0.560, 1.603] & 290 & [899, 1632] & 1.006 \\
$\alpha_{h,h',0}$ & 1.672 & 95.7 & 8.033 & [2.785, 11.699] & 61 & [547, 1755] & 1.021 \\
$\bm{\alpha}_{h,h'}$\textsuperscript{$\dagger$} & 2.365 & 100.0 & 3.064 & [1.515, 16.116] & 471 & [906, 1765] & 1.006 \\
\midrule
\multicolumn{8}{l}{\emph{NH-HMM}} \\
$\bm{\mu}$ & 0.084 & 94.1 & 0.204 & [0.047, 0.592] & 246 & [1055, 1858] & 1.014 \\
$\bm{\eta}$ & 0.061 & 95.7 & 0.079 & [0.051, 0.314] & 112 & [912, 1771] & 1.015 \\
$\bm{\Sigma}$ & 0.006 & 92.4 & 0.017 & [0.009, 0.031] & 226 & [1162, 1859] & 1.018 \\
$\bm{\rho}$ & 0.032 & 98.5 & 0.056 & [0.000, 0.214] & 173 & [1274, 2000] & 1.012 \\
$\bm{\tau}$ & 0.028 & 96.0 & 0.109 & [0.039, 0.181] & 113 & [828, 1839] & 1.015 \\
\addlinespace[3pt]
$\beta_{h,0}$ & 0.483 & 95.2 & 1.381 & [0.980, 3.411] & 89 & [570, 1337] & 1.023 \\
$\psi_h$\textsuperscript{$\dagger$} & 0.009 & 99.5 & 0.038 & [0.019, 0.098] & 245 & [576, 1338] & 1.012 \\
$\bm{\beta}_h$ & 0.364 & 91.7 & 0.981 & [0.743, 2.150] & 30 & [490, 1399] & 1.030 \\
$\alpha_{h,h',0}$ & 1.449 & 97.2 & 7.736 & [2.890, 11.737] & 70 & [479, 1468] & 1.012 \\
$\bm{\alpha}_{h,h'}$ & 7.795 & 96.6 & 7.429 & [2.495, 64.058] & 44 & [480, 1350] & 1.022 \\
\midrule
\multicolumn{8}{l}{\emph{HSMM}} \\
$\bm{\mu}$ & 0.055 & 96.2 & 0.217 & [0.047, 0.401] & 424 & [1449, 1916] & 1.005 \\
$\bm{\eta}$ & 0.029 & 95.8 & 0.086 & [0.070, 0.206] & 180 & [1113, 1804] & 1.006 \\
$\bm{\Sigma}$ & 0.006 & 93.0 & 0.016 & [0.009, 0.039] & 421 & [1361, 1909] & 1.005 \\
$\bm{\rho}$ & 0.017 & 98.2 & 0.061 & [0.000, 0.135] & 487 & [1461, 2000] & 1.005 \\
$\bm{\tau}$ & 0.030 & 93.3 & 0.106 & [0.037, 0.168] & 266 & [1324, 1900] & 1.006 \\
\addlinespace[3pt]
$\beta_{h,0}$ & 0.527 & 96.0 & 1.617 & [1.039, 3.074] & 82 & [740, 1538] & 1.015 \\
$\psi_h$ & 0.039 & 96.5 & 0.135 & [0.082, 0.237] & 75 & [774, 1565] & 1.015 \\
$\bm{\beta}_h$\textsuperscript{$\dagger$} & 0.087 & 99.2 & 0.447 & [0.306, 0.735] & 149 & [462, 918] & 1.022 \\
$\alpha_{h,h',0}$ & 1.334 & 95.8 & 3.391 & [1.416, 9.292] & 114 & [649, 1650] & 1.013 \\
$\bm{\alpha}_{h,h'}$\textsuperscript{$\dagger$} & 0.306 & 100.0 & 1.313 & [0.754, 3.385] & 371 & [1020, 1804] & 1.007 \\
\midrule
\multicolumn{8}{l}{\emph{NH-HSMM}} \\
$\bm{\mu}$ & 0.067 & 96.0 & 0.261 & [0.049, 0.429] & 127 & [988, 1748] & 1.013 \\
$\bm{\eta}$ & 0.034 & 96.2 & 0.099 & [0.052, 0.233] & 117 & [809, 1534] & 1.014 \\
$\bm{\Sigma}$ & 0.005 & 95.3 & 0.018 & [0.009, 0.026] & 82 & [1096, 1763] & 1.026 \\
$\bm{\rho}$ & 0.020 & 98.8 & 0.055 & [0.000, 0.152] & 418 & [1203, 1981] & 1.004 \\
$\bm{\tau}$ & 0.028 & 95.7 & 0.089 & [0.034, 0.197] & 84 & [799, 1731] & 1.008 \\
\addlinespace[3pt]
$\beta_{h,0}$ & 0.431 & 96.2 & 1.486 & [1.065, 2.584] & 227 & [497, 1151] & 1.018 \\
$\psi_h$ & 0.037 & 94.2 & 0.134 & [0.093, 0.210] & 193 & [471, 1187] & 1.017 \\
$\bm{\beta}_h$ & 0.227 & 96.0 & 0.713 & [0.578, 1.362] & 67 & [557, 1286] & 1.018 \\
$\alpha_{h,h',0}$ & 1.246 & 95.0 & 4.811 & [1.915, 9.489] & 63 & [363, 1262] & 1.018 \\
$\bm{\alpha}_{h,h'}$ & 3.356 & 96.4 & 4.173 & [1.670, 21.334] & 65 & [390, 1330] & 1.022 \\
\bottomrule
\end{tabular}
\end{table}
Table~\ref{tab:diag} reports the estimated emission parameters and latent process coefficients. The emission parameters are recovered accurately in every scenario, with small RMSE and coverage between $92\%$ and $99\%$. The chains converge and mix well, since $\hat{R}_{\max}$ never exceeds $1.04$ and the $5\%$ quantile of the ESS is always close to or above $800$, demonstrating that few low values of ESS are isolated. The coefficients of the latent process are harder to estimate. When a family of coefficients is zero in the generating process, its RMSE is small and its coverage close to $100\%$, which indicates that the horseshoe shrinks it towards zero, while the non-null hazard coefficients $\psi_h$ and $\bm{\beta}_h$ are recovered with a modest error and a coverage between $92\%$ and $97\%$. The coefficients of the switching probabilities have instead much wider intervals, as expected from the smaller information discussed in Section~\ref{sec:latent}, and the RMSE of the non-null $\bm{\alpha}_{h,h'}$ is driven by a few datasets in which some transitions are rare and the posterior mean lies in the heavy tail of the horseshoe, as shown by the $95\%$ quantile of the CI length, much larger than its median. Mixing is also slower than for the emission parameters, but the $5\%$ quantile of the ESS remains above $350$ and $\hat{R}_{\max}$ still below $1.04$ in every scenario.

Table~\ref{tab:kl_recovery} reports the shrinkage effect, showing the differences between the whole-model results and those obtained for each regime. The sub-models are recovered in at least $97\%$ of the datasets for the whole model, with clear-cut decisions highlighted by the probabilities. At the level of the regimes, the components that are null in the generating process, marked by $\dagger$, are declared negligible in at least $98\%$ of the regimes, with probabilities between $0.021$ and $0.034$, so that the rule rarely retains an absent effect. A larger error happens for the non-null components, where the dwell-time is declared relevant in $89.5\%$ and $84.8\%$ of the regimes in the HSMM and NH-HSMM scenarios, the covariates are declared relevant in at least $92.7\%$ of them. As a consequence, the sub-model of a single regime is recovered in $84.8\%$ to $97.0\%$ of the regimes, with probability between $0.90$ and $0.98$.

Finally, Table~\ref{tab:regime-recovery} shows that the true number of regimes is recovered in at least $98\%$ of the datasets of every scenario, with an average ARI that decreases from $0.97$ in the HMM to $0.87$ in the NH-HSMM, as the latent structure becomes richer. The posterior distribution of the number of occupied regimes, shown in Figure~\ref{fig:posterior_C}, puts on the true value $C = 4$ an average probability between $0.95$ in the HMM and $0.996$ in the NH-HSMM, and that of the number of active regimes between $0.89$ and $0.99$ on $K = 4$. Additional regimes are rarely occupied, since observations fall outside the four main regimes in less than $5\%$ of the draws, and in those draws they are typically either three or five.

\begin{table}[t]
\centering
\caption{Percentage of correct decisions of rule~\eqref{eq:kl_rule} on the dwell-time, on the covariates, and of recovered sub-models, over the datasets (whole model) and over all the regimes of all the datasets (each regime). In brackets, the confidence probability $p(c)$. $\dagger$ marks the components that are null in the generating process.}
\label{tab:kl_recovery}
\begin{adjustbox}{max width=\columnwidth}
\begin{tabular}{l ccc ccc}
\toprule
& \multicolumn{3}{c}{Whole model} & \multicolumn{3}{c}{Each regime} \\
\cmidrule(lr){2-4}\cmidrule(lr){5-7}
Scenario & Dwell-time & Covariates & Sub-model & Dwell-time & Covariates & Sub-model \\
\midrule
HMM     & \phantom{0}99.0\rlap{$^{\dagger}$} & \phantom{0}98.0\rlap{$^{\dagger}$} & \phantom{0}97.0  & \phantom{0}98.2\rlap{$^{\dagger}$} & \phantom{0}98.7\rlap{$^{\dagger}$} & \phantom{0}97.0 \\
        & {\scriptsize $(0.018)$} & {\scriptsize $(0.035)$} & {\scriptsize $(0.931)$} & {\scriptsize $(0.030)$} & {\scriptsize $(0.034)$} & {\scriptsize $(0.904)$} \\[2pt]
NH-HMM  & \phantom{0}99.0\rlap{$^{\dagger}$} & 100.0 & \phantom{0}99.0 & \phantom{0}99.5\rlap{$^{\dagger}$} & \phantom{0}92.7 & \phantom{0}92.2 \\
        & {\scriptsize $(0.009)$} & {\scriptsize $(1.000)$} & {\scriptsize $(0.990)$} & {\scriptsize $(0.022)$} & {\scriptsize $(0.969)$} & {\scriptsize $(0.911)$} \\[2pt]
HSMM    & 100.0 & 100.0\rlap{$^{\dagger}$} & 100.0 & \phantom{0}89.5 & \phantom{0}98.8\rlap{$^{\dagger}$} & \phantom{0}88.5 \\
        & {\scriptsize $(1.000)$} & {\scriptsize $(0.013)$} & {\scriptsize $(0.988)$} & {\scriptsize $(0.992)$} & {\scriptsize $(0.021)$} & {\scriptsize $(0.911)$} \\[2pt]
NH-HSMM & 100.0 & 100.0 & 100.0 & \phantom{0}84.8 & 100.0 & \phantom{0}84.8 \\
        & {\scriptsize $(1.000)$} & {\scriptsize $(1.000)$} & {\scriptsize $(1.000)$} & {\scriptsize $(0.984)$} & {\scriptsize $(1.000)$} & {\scriptsize $(0.977)$} \\
\bottomrule
\end{tabular}
\end{adjustbox}
\end{table}

\begin{figure}[t]
\centering
\begin{tikzpicture}
\node[font=\small] at (2.10,0.95) {Occupied regimes $C$};
\node[font=\footnotesize] at (0.53,0.50) {$3$};
\node[font=\footnotesize] at (1.58,0.50) {$4$\textsuperscript{*}};
\node[font=\footnotesize] at (2.62,0.50) {$5$};
\node[font=\footnotesize] at (3.68,0.50) {$6$};
\node[font=\footnotesize, anchor=east] at (-0.1,-0.25) {HMM};
\fill[black!41] (0.02,-0.48) rectangle (1.03,-0.02);
\node[font=\footnotesize, text=black] at (0.53,-0.25) {1.9};
\fill[black!84] (1.07,-0.48) rectangle (2.08,-0.02);
\node[font=\footnotesize, text=white] at (1.58,-0.25) {95.2};
\fill[black!45] (2.12,-0.48) rectangle (3.13,-0.02);
\node[font=\footnotesize, text=black] at (2.62,-0.25) {2.8};
\node[font=\footnotesize, text=black] at (3.68,-0.25) {--};
\node[font=\footnotesize, anchor=east] at (-0.1,-0.75) {NH-HMM};
\fill[black!33] (0.02,-0.98) rectangle (1.03,-0.52);
\node[font=\footnotesize, text=black] at (0.53,-0.75) {0.9};
\fill[black!84] (1.07,-0.98) rectangle (2.08,-0.52);
\node[font=\footnotesize, text=white] at (1.58,-0.75) {97.9};
\fill[black!34] (2.12,-0.98) rectangle (3.13,-0.52);
\node[font=\footnotesize, text=black] at (2.62,-0.75) {1.1};
\node[font=\footnotesize, text=black] at (3.68,-0.75) {--};
\node[font=\footnotesize, anchor=east] at (-0.1,-1.25) {HSMM};
\node[font=\footnotesize, text=black] at (0.53,-1.25) {--};
\fill[black!84] (1.07,-1.48) rectangle (2.08,-1.02);
\node[font=\footnotesize, text=white] at (1.58,-1.25) {99.0};
\fill[black!33] (2.12,-1.48) rectangle (3.13,-1.02);
\node[font=\footnotesize, text=black] at (2.62,-1.25) {1.0};
\node[font=\footnotesize, text=black] at (3.68,-1.25) {--};
\node[font=\footnotesize, anchor=east] at (-0.1,-1.75) {NH-HSMM};
\node[font=\footnotesize, text=black] at (0.53,-1.75) {--};
\fill[black!84] (1.07,-1.98) rectangle (2.08,-1.52);
\node[font=\footnotesize, text=white] at (1.58,-1.75) {99.6};
\fill[black!22] (2.12,-1.98) rectangle (3.13,-1.52);
\node[font=\footnotesize, text=black] at (2.62,-1.75) {0.4};
\node[font=\footnotesize, text=black] at (3.68,-1.75) {--};
\node[font=\small] at (7.62,0.95) {Active regimes $K$};
\node[font=\footnotesize] at (5.53,0.50) {$3$};
\node[font=\footnotesize] at (6.58,0.50) {$4$\textsuperscript{*}};
\node[font=\footnotesize] at (7.62,0.50) {$5$};
\node[font=\footnotesize] at (8.68,0.50) {$6$};
\node[font=\footnotesize] at (9.73,0.50) {$7$};
\fill[black!40] (5.02,-0.48) rectangle (6.03,-0.02);
\node[font=\footnotesize, text=black] at (5.53,-0.25) {1.8};
\fill[black!83] (6.07,-0.48) rectangle (7.08,-0.02);
\node[font=\footnotesize, text=white] at (6.58,-0.25) {88.9};
\fill[black!57] (7.12,-0.48) rectangle (8.13,-0.02);
\node[font=\footnotesize, text=white] at (7.62,-0.25) {8.4};
\fill[black!31] (8.17,-0.48) rectangle (9.18,-0.02);
\node[font=\footnotesize, text=black] at (8.68,-0.25) {0.8};
\fill[black!9] (9.22,-0.48) rectangle (10.23,-0.02);
\node[font=\footnotesize, text=black] at (9.73,-0.25) {0.1};
\fill[black!32] (5.02,-0.98) rectangle (6.03,-0.52);
\node[font=\footnotesize, text=black] at (5.53,-0.75) {0.9};
\fill[black!84] (6.07,-0.98) rectangle (7.08,-0.52);
\node[font=\footnotesize, text=white] at (6.58,-0.75) {96.0};
\fill[black!45] (7.12,-0.98) rectangle (8.13,-0.52);
\node[font=\footnotesize, text=black] at (7.62,-0.75) {2.9};
\fill[black!11] (8.17,-0.98) rectangle (9.18,-0.52);
\node[font=\footnotesize, text=black] at (8.68,-0.75) {0.1};
\node[font=\footnotesize, text=black] at (9.73,-0.75) {--};
\node[font=\footnotesize, text=black] at (5.53,-1.25) {--};
\fill[black!84] (6.07,-1.48) rectangle (7.08,-1.02);
\node[font=\footnotesize, text=white] at (6.58,-1.25) {97.8};
\fill[black!42] (7.12,-1.48) rectangle (8.13,-1.02);
\node[font=\footnotesize, text=black] at (7.62,-1.25) {2.1};
\fill[black!8] (8.17,-1.48) rectangle (9.18,-1.02);
\node[font=\footnotesize, text=black] at (8.68,-1.25) {0.1};
\node[font=\footnotesize, text=black] at (9.73,-1.25) {--};
\node[font=\footnotesize, text=black] at (5.53,-1.75) {--};
\fill[black!84] (6.07,-1.98) rectangle (7.08,-1.52);
\node[font=\footnotesize, text=white] at (6.58,-1.75) {99.1};
\fill[black!32] (7.12,-1.98) rectangle (8.13,-1.52);
\node[font=\footnotesize, text=black] at (7.62,-1.75) {0.9};
\node[font=\footnotesize, text=black] at (8.68,-1.75) {--};
\node[font=\footnotesize, text=black] at (9.73,-1.75) {--};
\end{tikzpicture}
\caption{Posterior probabilities (\%) of the number of occupied regimes $C$ and of active regimes $K$, averaged over the $100$ datasets of each scenario; the shading is on a logarithmic scale, a dash marks probabilities below $0.05\%$ and $^{*}$ the true value.}
\label{fig:posterior_C}
\end{figure}

\begin{table}[t]
\centering
\caption{Recovery of the number of regimes: percentage of datasets in which $\hat{C}=4$, average ARI between the minVI partition and the true allocation over the datasets, and posterior probabilities of $C=4$ and $K=4$, averaged over the datasets.}
\label{tab:regime-recovery}
\begin{tabular}{l S[table-format=3.0] S[table-format=1.3] S[table-format=1.3] S[table-format=1.3]}
\toprule
Scenario & {\% $\hat{C}=4$} & {ARI} & {$\Pr(C=4\mid\text{data})$} & {$\Pr(K=4\mid\text{data})$} \\
\midrule
HMM     & 98  & 0.970 & 0.952 & 0.889 \\
NH-HMM  & 99  & 0.943 & 0.979 & 0.960 \\
HSMM    & 100 & 0.900 & 0.990 & 0.978 \\
NH-HSMM & 100 & 0.869 & 0.996 & 0.991 \\
\bottomrule
\end{tabular}
\end{table}
\section{Real data application}
\label{sec:realdata}
\begin{figure}[t]
    \centering
    \includegraphics[max width=\textwidth]{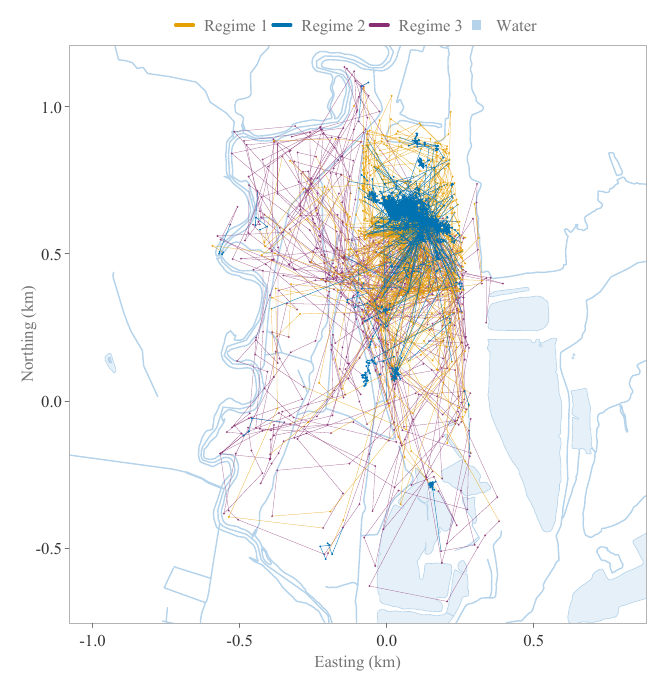}
    \caption{Trajectory of the fox, with each displacement coloured by its regime in the minVI partition and the surface water bodies in light blue.}
    \label{fig:maps}
\end{figure}

We apply the proposed model to the trajectory of a red fox (\textit{Vulpes vulpes}) from a GPS tracking study conducted in the wet grasslands of central southern England \citep{Porteus2023}, whose data are publicly available through the Movebank Data Repository \citep{Porteus2024data}. The foxes were fitted with GPS collars that recorded their position every $10$ minutes during the wader nesting season, from March to June, at Britford in 2016--17 and at Somerley in 2018--19. We analyse one fox, whose record is long and nearly complete, with $T = 5\,431$ time points, of which $151$ have a missing location, over a home range of roughly $1$ to $2$\,km$^2$, shown in Figure~\ref{fig:maps}. Positions are expressed in kilometres with respect to the first recorded location.

We associate with each time point four exogenous covariates, which enter both the hazard and the switching probabilities, so that $\bm{z}_t = \bm{x}_t$ and $p_q = p_\omega = 4$. We include temperature, already provided together with the tracking data, shortwave solar radiation at ground level retrieved from the historical archive of \texttt{Open-Meteo.com} weather API, a binary indicator equal to one during daylight computed from local sunrise and sunset times, and distance from the nearest surface water body, computed from the geometries of lakes, rivers, canals and wetlands available in OpenStreetMap. Temperature, radiation and the day/night indicator capture different aspects of the daily cycle, which is particularly relevant given that the foxes considered in this study are predominantly active at twilight and during the night \citep{Porteus2023}. Rather than selecting a subset of these covariates a priori, we include them simultaneously and rely on the horseshoe prior to identify those most relevant to the latent process. Continuous covariates are standardised, while missing locations and covariate values are treated as unknown quantities and sampled within the MCMC algorithm, as detailed in Section~\ref{sec:inference}.

\subsection{Results}
\label{sec:real_results}

We use the same priors, MCMC settings and post-processing as in the simulation study, that is, two chains of $200\,000$ iterations with a burn-in of $150\,000$ and thinning $50$, giving $2\,000$ posterior draws, with $M = 12$, labels aligned by ECR and the representative partition given by minVI. The potential scale reduction factor is below $1.1$ and the ESS above $85$ for all the parameters. The posterior of the number of occupied regimes puts all its mass on $C = 3$, with $\Pr(K = 3 \mid \text{data}) = 0.999$, and the minVI partition, shown in Figure~\ref{fig:maps}, has three regimes.

Table~\ref{tab:S18F02_emission} reports the emission parameters. Regime~2, the most occupied, with $69\%$ of the time points, is a resting state, since its persistent displacement is about $2.5$\,m in $10$ minutes, so that the fox remains essentially in the same place. Regimes~1 and~3 are instead movement regimes, both BCRWs dominated by attraction, since $\rho_1$ and $\rho_3$ are close to zero, so that $\bm{\eta}_1$ and $\bm{\eta}_3$ enter the mean with a small weight and their posteriors are wide. Regime~1, with $17\%$ of the time points, describes a localised movement, strongly attracted towards $\bm{\mu}_1$, $\tau_1 \approx 0.5$, so that in each interval the fox is expected to cover about half of its distance from it. Regime~3, with $14\%$, has a weaker attraction, $\tau_3 \approx 0.18$, and a larger variability of the displacements, which give it a wider roaming area, as shown in Figure~\ref{fig:maps}; the two attractors lie about $0.4$\,km apart.

\begin{table}[t]
\centering
\caption{Posterior medians and $95\%$ credible intervals (in brackets) of the STAP emission parameters, with the type of movement and the posterior mean share of time points of each regime. For Regime~2 the posterior of $\rho_2$ is concentrated on $1$, so that $\bm{\mu}_2$ and $\tau_2$ do not enter the model and are marked by a dash. The components of $\bm{\eta}_h$ are expressed with respect to the previous heading, as are those of $\bm{\Sigma}_h$ when $\rho_h = 1$, and positions are in kilometres from the first recorded location.}
\label{tab:S18F02_emission}
\begin{adjustbox}{max width=\columnwidth}
\begin{tabular}{l r@{\ }l r@{\ }l r@{\ }l}
\toprule
& \multicolumn{2}{c}{Regime 1 (BCRW, $17\%$)} & \multicolumn{2}{c}{Regime 2 (CRW, $69\%$)} & \multicolumn{2}{c}{Regime 3 (BCRW, $14\%$)} \\
\midrule
$\rho_h$ & $0.055$ & {\small $[0.003, 0.380]$} & $1.000$ & {\small $[1.000, 1.000]$} & $0.016$ & {\small $[0.006, 0.054]$} \\
$\tau_h$ & $0.510$ & {\small $[0.438, 0.759]$} & \multicolumn{2}{c}{--} & $0.175$ & {\small $[0.141, 0.209]$} \\[3pt]
$\mu_{h,1}$ & $0.085$ & {\small $[0.068, 0.100]$} & \multicolumn{2}{c}{--} & $-0.100$ & {\small $[-0.172, -0.037]$} \\
$\mu_{h,2}$ & $0.601$ & {\small $[0.577, 0.623]$} & \multicolumn{2}{c}{--} & $0.205$ & {\small $[0.096, 0.289]$} \\[3pt]
$\eta_{h,1}$ & $0.383$ & {\small $[0.052, 5.667]$} & $-0.0025$ & {\small $[-0.0032, -0.0018]$} & $3.299$ & {\small $[0.947, 7.972]$} \\
$\eta_{h,2}$ & $-0.022$ & {\small $[-1.295, 0.440]$} & $-0.0002$ & {\small $[-0.0009, 0.0005]$} & $-0.253$ & {\small $[-1.464, 0.524]$} \\[3pt]
$\sigma^2_{11,h} \times 10^{2}$ & $0.850$ & {\small $[0.754, 0.958]$} & $0.044$ & {\small $[0.042, 0.046]$} & $1.700$ & {\small $[1.502, 1.933]$} \\
$\sigma_{12,h} \times 10^{2}$ & $0.010$ & {\small $[-0.080, 0.093]$} & $-0.001$ & {\small $[-0.002, 0.001]$} & $-0.201$ & {\small $[-0.388, -0.031]$} \\
$\sigma^2_{22,h} \times 10^{2}$ & $1.060$ & {\small $[0.921, 1.209]$} & $0.040$ & {\small $[0.038, 0.042]$} & $2.638$ & {\small $[2.348, 3.036]$} \\
\bottomrule
\end{tabular}
\end{adjustbox}
\end{table}

The latent process is assessed with the decision rule of Section~\ref{sec:selection} at both levels. Table~\ref{tab:S18F02_submodels} reports, for each regime and for the whole model, the posterior probability of each sub-model. The selected sub-model is the NH-HSMM for Regimes~1 and~3, with probabilities $0.57$ and $0.80$, the NH-HMM for Regime~2, with probability $0.73$, and the NH-HSMM for the whole model, with probability $0.76$. In every regime the probability is shared between the two sub-models with covariates, so that the covariates are relevant everywhere and the uncertainty concerns only the dwell-time, which is selected for Regimes~1 and~3 but not for Regime~2, with a clear-cut decision for Regime~3 and a borderline one for Regime~1, where the probability of the NH-HSMM is only slightly above $\tfrac12$. To interpret the relevant groups, Tables~\ref{tab:S18F02_beta} and~\ref{tab:S18F02_alpha} report the posterior estimates of the single coefficients and the corresponding decisions of the rule.

\begin{table}[t]
\centering
\caption{Posterior probability of each sub-model of Table~\ref{tab:submodels}, for each regime and for the whole model, given by the share of draws in which the decisions on the dwell-time and on the covariates give that sub-model. The selected sub-model is in bold.}
\label{tab:S18F02_submodels}
\begin{tabular}{l cccc}
\toprule
 & HMM & NH-HMM & HSMM & NH-HSMM \\
\midrule
Regime 1    & $0.000$ & $0.429$ & $0.000$ & $\bm{0.571}$ \\
Regime 2    & $0.000$ & $\bm{0.732}$ & $0.000$ & $0.268$ \\
Regime 3    & $0.000$ & $0.204$ & $0.000$ & $\bm{0.796}$ \\
\midrule
Whole model & $0.000$ & $0.240$ & $0.000$ & $\bm{0.760}$ \\
\bottomrule
\end{tabular}
\end{table}

\begin{table}[t]
\centering
\caption{Posterior medians, $95\%$ credible intervals (second row) and probabilities in~\eqref{eq:kl_rule} (third row) of the hazard coefficients. For $\psi_h$ the probability is that of the dwell-time component of regime $h$, and for the covariates that of the rule applied to each coefficient, with the loss $L^{q}_h$ in~\eqref{eq:kl_split}. Relevant coefficients are in bold, and the intercepts, which have no horseshoe prior, have no probability.}
\label{tab:S18F02_beta}
\setlength{\tabcolsep}{4pt}
\begin{adjustbox}{max width=\columnwidth}
\begin{tabular}{l cccccc}
\toprule
Regime & $\beta_{h,0}$ & $\psi_h$ & Temperature & Radiation & Day/night & Water dist. \\
\midrule
1 & $-1.476$ & $\bm{0.083}$ & $-0.050$ & $-0.018$ & $-0.058$ & $\bm{0.769}$ \\
  & {\scriptsize $[-1.939, -0.983]$} & {\scriptsize $[-0.004, 0.235]$} & {\scriptsize $[-0.367, 0.163]$} & {\scriptsize $[-0.343, 0.229]$} & {\scriptsize $[-0.664, 0.273]$} & {\scriptsize $[0.514, 1.026]$} \\
  & & {\scriptsize $0.57$} & {\scriptsize $0.20$} & {\scriptsize $0.08$} & {\scriptsize $0.16$} & {\scriptsize $1.00$} \\[3pt]
2 & $-1.946$ & $0.013$ & $-0.053$ & $\bm{-0.356}$ & $\bm{-1.840}$ & $\bm{0.270}$ \\
  & {\scriptsize $[-2.292, -1.621]$} & {\scriptsize $[-0.003, 0.023]$} & {\scriptsize $[-0.291, 0.121]$} & {\scriptsize $[-0.666, -0.086]$} & {\scriptsize $[-2.305, -1.404]$} & {\scriptsize $[0.070, 0.482]$} \\
  & & {\scriptsize $0.27$} & {\scriptsize $0.01$} & {\scriptsize $0.59$} & {\scriptsize $1.00$} & {\scriptsize $0.52$} \\[3pt]
3 & $-3.571$ & $\bm{0.118}$ & $\bm{-0.890}$ & $-0.437$ & $0.400$ & $\bm{0.683}$ \\
  & {\scriptsize $[-7.039, -1.894]$} & {\scriptsize $[0.014, 0.234]$} & {\scriptsize $[-1.676, -0.154]$} & {\scriptsize $[-4.823, 0.256]$} & {\scriptsize $[-0.431, 3.949]$} & {\scriptsize $[0.256, 1.087]$} \\
  & & {\scriptsize $0.80$} & {\scriptsize $0.94$} & {\scriptsize $0.41$} & {\scriptsize $0.07$} & {\scriptsize $0.96$} \\
\bottomrule
\end{tabular}
\end{adjustbox}
\end{table}

\begin{figure}[t]
    \centering
    \includegraphics[max width=\textwidth]{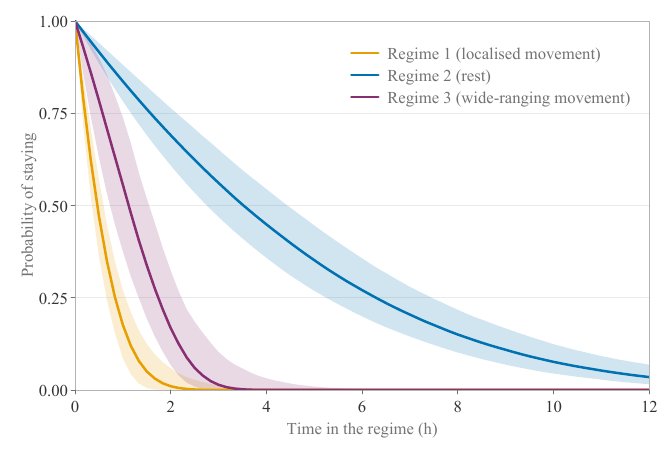}
    \caption{Posterior median (lines) and $95\%$ credible intervals (bands) of the probability that a sojourn in each regime lasts longer than the time on the horizontal axis, computed from the hazard~\eqref{eq:hazard} with the covariates fixed at their average value over the time points in which the fox can leave the regime.}
    \label{fig:dwell}
\end{figure}

\begin{table}[t]
\centering
\caption{Posterior medians, $95\%$ credible intervals (second row) and probabilities in~\eqref{eq:kl_rule} (third row) of the coefficients of the switching probabilities, reported as contrasts $\bm{\alpha}_{h,h'} - \bm{\alpha}_{h,h^*}$ between the destination $h'$ and the reference destination $h^*$, with the loss $L^{\omega}_h$ in~\eqref{eq:kl_split}. Relevant coefficients are in bold, and the intercepts, which have no horseshoe prior, have no probability.}
\label{tab:S18F02_alpha}
\setlength{\tabcolsep}{4pt}
\begin{adjustbox}{max width=\columnwidth}
\begin{tabular}{l ccccc}
\toprule
Contrast & Intercept & Temperature & Radiation & Day/night & Water dist. \\
\midrule
$1\to3$ vs $1\to2$ & $-0.439$ & $0.089$ & $-0.158$ & $\bm{-3.624}$ & $-0.377$ \\
  & {\scriptsize $[-4.688, 0.931]$} & {\scriptsize $[-0.381, 0.868]$} & {\scriptsize $[-5.536, 0.850]$} & {\scriptsize $[-35.733, -0.826]$} & {\scriptsize $[-1.415, 0.354]$} \\
  & & {\scriptsize $0.22$} & {\scriptsize $0.34$} & {\scriptsize $0.94$} & {\scriptsize $0.41$} \\[3pt]
$2\to3$ vs $2\to1$ & $-1.932$ & $-0.328$ & $\bm{-1.259}$ & $\bm{-1.819}$ & $-0.082$ \\
  & {\scriptsize $[-7.658, 0.438]$} & {\scriptsize $[-1.704, 0.259]$} & {\scriptsize $[-8.396, 0.942]$} & {\scriptsize $[-44.525, 0.399]$} & {\scriptsize $[-1.001, 0.372]$} \\
  & & {\scriptsize $0.28$} & {\scriptsize $0.61$} & {\scriptsize $0.54$} & {\scriptsize $0.09$} \\[3pt]
$3\to2$ vs $3\to1$ & $-1.040$ & $0.185$ & $0.345$ & $0.005$ & $-0.456$ \\
  & {\scriptsize $[-3.407, 3.722]$} & {\scriptsize $[-0.474, 1.648]$} & {\scriptsize $[-1.279, 6.634]$} & {\scriptsize $[-2.049, 3.876]$} & {\scriptsize $[-1.615, 0.148]$} \\
  & & {\scriptsize $0.30$} & {\scriptsize $0.41$} & {\scriptsize $0.02$} & {\scriptsize $0.37$} \\
\bottomrule
\end{tabular}
\end{adjustbox}
\end{table}

Table~\ref{tab:S18F02_beta} shows which covariates drive the hazard of each regime. In Regime~1, the localised movement, the relevant effects are the dwell-time and the distance from water, both positive, so that the fox tends to leave this regime as the time spent in it grows and as it moves away from water. In Regime~2, the resting state, the day/night indicator is relevant, with probability $1.00$, and its negative coefficient lowers the probability of leaving rest during daylight, in line with \citet{Porteus2023}, who found the foxes of this study two to three times more likely to be active at twilight and at night than during the day. Radiation and the distance from water are also relevant, with probabilities $0.59$ and $0.52$, close to $\tfrac12$, so that rest is less likely to end when radiation is high and more likely to end far from water, while the dwell-time is not relevant, with probability $0.27$. In Regime~3, the wide-ranging movement, the hazard increases with the dwell-time and with the distance from water and decreases with temperature, so that this regime lasts longer in warmer conditions and close to water, while radiation and the day/night indicator are not relevant, with probabilities $0.41$ and $0.07$. Figure~\ref{fig:dwell} translates these coefficients into the probability of remaining in each regime as a function of the dwell-time already spent in it, while covariates are set at their average value in the regime. The resting regime is by far the most persistent, with a median duration of about $3.5$ hours, against roughly $0.7$ and $1.3$ hours for the localised and the wide-ranging movements respectively.

Table~\ref{tab:S18F02_alpha} shows where the fox moves when it leaves a regime. When it moves out from Regime~1, the day/night indicator is relevant, with probability $0.94$, and its negative contrast favours Regime~2 over Regime~3, so that during daylight the fox passes from the localised movement to rest rather than to the wide-ranging movement. When it leaves Regime~2, radiation and the day/night indicator are relevant, with probabilities $0.61$ and $0.54$, and both have negative medians, which point towards the localised rather than the wide-ranging movement, although their credible intervals include zero and their probabilities are close to $\tfrac12$. When it leaves Regime~3, no covariate is relevant, with probabilities at most $0.41$.

\section{Discussion}
\label{sec:discussion}
The proposed Bayesian NH-HSMM provides a flexible framework for identifying heterogeneous latent dynamics in sequential data, in which both the number of regimes and the structure of the latent process are inferred jointly. Horseshoe priors on both dwell-time and covariate coefficients shrink irrelevant effects towards zero, and a decision rule based on the Kullback--Leibler loss identifies the selected structure for the whole model and specifically for each regime, allowing different latent-process specifications to emerge across them. The number of regimes is also inferred from the data through a mixture-of-finite-mixtures prior, which accommodates uncertainty in model complexity while ensuring well-defined switching probabilities.

The simulation study reports accurate recovery of the main features of the data-generating process, including the model parameters and the number of regimes. It also provides encouraging evidence for the performance of the decision rule in identifying the underlying latent-process structure. 

The application to red fox tracking data shows how the proposed framework can capture different behavioural patterns, identifying three regimes corresponding to two distinct movements towards attraction points and a resting behaviour. Although the selected model for the overall latent process is the NH-HSMM, the regime-specific analysis reveals that elapsed dwell-time effects are relevant only for the two movement regimes, whereas the resting regime follows an NH-HMM. Covariate effects also differ across regimes. For instance, daylight reduces the probability of leaving the resting regime and, upon leaving the localised movement regime, favours a transition towards rest rather than wide-ranging movement. Overall, these findings illustrate how the proposed framework can provide a more detailed understanding of behavioural dynamics by allowing the mechanisms governing transitions to vary across regimes.

Future work points to several directions. Extending the model to the joint analysis of several individuals is of primary interest, possibly with coefficients of the latent process shared or partially pooled across animals. Also, the combination of the same latent structure with different emission distributions may further highlight the generality of the proposed approach to other settings. Other hazard specifications could also be considered since, in \eqref{eq:hazard}, the elapsed dwell-time enters linearly through a single coefficient, while a different link function or a nonlinear effect of the dwell-time would allow more flexible dependencies. Finally, since the complementary log-log link follows from a continuous-time hazard integrated over each time interval, a natural extension is a continuous-time formulation of the model, which would accommodate observations at irregular times, such as the GPS fixes that are missing in our application and are currently treated as missing values.

\section*{Data and code availability} The Julia code implementation of the proposed method is available at \url{https://github.com/RiccardoRacca315163/NH-HSMM-model-selection}, while the red fox data are publicly available through the Movebank Data Repository \citep{Porteus2024data}.  

\bibliographystyle{plainnat}
\bibliography{reference}

\newpage
\appendix

\section{Markov chain Monte Carlo algorithm}
\label{app:mcmc}
\setcounter{equation}{0}
\renewcommand{\theequation}{A.\arabic{equation}}

In this appendix we give the full conditional distributions and the Metropolis--Hastings steps of the algorithm outlined in Section~\ref{sec:inference}. Section~\ref{app:latent} covers the latent process and the moves on the number of active regimes, and Section~\ref{app:emission} the emission parameters.

As in Section~\ref{sec:random_K}, we call \emph{occupied} the active regimes visited by the latent path, here including $u_0$, and \emph{empty} the other $K - C$ active regimes. For each regime $h$, $\mathcal{T}_h = \{t \in \{1,\dots,T\} : u_t = h\}$ collects the times it governs, with $N_h = |\mathcal{T}_h|$, and $\mathcal{E}_h = \{t \in \{1,\dots,T\} : u_{t-1} = h,\ u_t \neq h\}$ the times at which the chain leaves it, while $\mathcal{E} = \bigcup_h \mathcal{E}_h$ collects all the exits. The parameters that do not enter the likelihood, such as the emission and hazard parameters of the regimes that are not occupied, are drawn from their prior.

\subsection{Latent process}
\label{app:latent}

\paragraph{Sampling $u_t$, $u_0$ and $d_1$.}
For $t = 0, \dots, T$, let $\tau_t$ be the first time after $t+1$ at which the chain is in a regime different from $u_{t+1}$,
\begin{equation*}
\tau_t = \min\big(\{t' \in \{t+2, \dots, T\} : u_{t'} \neq u_{t+1}\} \cup \{T\}\big),
\end{equation*}
so that $\tau_t = T$ when the chain never leaves $u_{t+1}$ before the end of the series. Changing $u_t$ modifies the emission of $\bm{y}_t$, the transition into $u_t$ and the dwell-times $d_{t+1}, \dots, d_{\tau_t}$, while the transitions after $\tau_t$ do not depend on $u_t$, since the dwell-time restarts from zero when the chain leaves $u_{t+1}$. For $t = 1, \dots, T$ and $h = 1, \dots, K$,
\begin{equation}
\Pr(u_t = h \mid \cdots) \propto f\big(\bm{y}_t \mid \bm{y}_{<t}, \bm{\theta}_h\big) \prod_{t'=t}^{\tau_t} \gamma_{t',u_{t'-1},u_{t'}}(K),
\label{eq:app_u}
\end{equation}
where $f$ is the density of $F$ in \eqref{eq:model} and the transition probabilities are computed with $u_t = h$ and with the dwell-times that follow from it. The full conditional of $u_0$ has the same form, without the emission term and with the product running from $t' = 1$ to $\tau_0$; its uniform prior on the active regimes cancels. When $K = 1$ the path is constant and is not updated.

The dwell-time $d_1$ is updated by a Metropolis--Hastings step. From the current value, the proposal is $d_1^* = d_1 - 1$ or $d_1^* = d_1 + 1$ with equal probabilities, and $d_1^* = 1$ when $d_1 = 0$. Since $d_1$ only affects the transitions up to time $\tau_0$, the proposal is accepted with probability
\begin{equation*}
\min\bigg\{1,\ \Big(\frac{1}{2}\Big)^{d_1^* - d_1} \frac{q(d_1 \mid d_1^*)}{q(d_1^* \mid d_1)} \prod_{t'=1}^{\tau_0} \frac{\gamma^*_{t',u_{t'-1},u_{t'}}(K)}{\gamma_{t',u_{t'-1},u_{t'}}(K)}\bigg\},
\end{equation*}
where the first factor is the ratio of the geometric prior, $\gamma^*$ denotes the transition probabilities computed with $d_1^*$, and the proposal ratio is $q(d_1 \mid d_1^*)/q(d_1^* \mid d_1)$.
\paragraph{Sampling $\beta_{h,0}$, $\psi_h$ and $\bm{\beta}_h$.}
For each occupied regime $h$, the vector $(\beta_{h,0}, \psi_h, \bm{\beta}_h^\top)^\top$ is updated jointly by elliptical slice sampling \citep{murray2010}, with the Gaussian prior in \eqref{eq:full_model} at the current scales and the likelihood of the transitions out of regime $h$,
\begin{equation*}
\prod_{t:\,u_{t-1} = h} (1 - q_{t,h})^{\mathds{1}\{u_t = h\}}\, q_{t,h}^{\mathds{1}\{u_t \neq h\}},
\end{equation*}
since the switching probabilities do not depend on these coefficients.

\paragraph{Sampling $\alpha_{h,h',0}$ and $\bm{\alpha}_{h,h'}$.}
We write $\tilde{\bm{z}}_t = (1, \bm{z}_t^\top)^\top$ and $\tilde{\bm{\alpha}}_{h,h'} = (\alpha_{h,h',0}, \bm{\alpha}_{h,h'}^\top)^\top$, so that the exponent in \eqref{eq:omega} is $\tilde{\bm{z}}_t^\top \tilde{\bm{\alpha}}_{h,h'}$ and the prior of $\tilde{\bm{\alpha}}_{h,h'}$ is $\mathcal{N}(\bm{0}, \bm{\Lambda}_h)$, with $\bm{\Lambda}_h = \operatorname{diag}(\sigma^2_\alpha, \lambda^2_{\alpha,h,1}\xi_2^2, \dots, \lambda^2_{\alpha,h,p_\omega}\xi_2^2)$. For each occupied regime $h$ with $\mathcal{E}_h \neq \emptyset$ and $K \geq 3$, the destinations $h' \leq K$, $h' \neq h$, are updated one at a time, given the others. For $t \in \mathcal{E}_h$, let $y_{h',t} = \mathds{1}\{u_t = h'\}$ indicate whether the chain moves to $h'$ when it leaves $h$, and let
\begin{equation*}
\upsilon_{h',t} = \log \sum_{k \leq K,\ k \notin \{h,h'\}} \exp\big(\tilde{\bm{z}}_t^\top \tilde{\bm{\alpha}}_{h,k}\big), \qquad \chi_{h',t} = \tilde{\bm{z}}_t^\top \tilde{\bm{\alpha}}_{h,h'} - \upsilon_{h',t},
\end{equation*}
where $\upsilon_{h',t}$ collects the other destinations and does not depend on $\tilde{\bm{\alpha}}_{h,h'}$. With this notation, $\omega_{t,h,h'} = \exp(\chi_{h',t}) / \{1 + \exp(\chi_{h',t})\}$, while for $u_t \neq h'$ the probability $\omega_{t,h,u_t}$ depends on $\tilde{\bm{\alpha}}_{h,h'}$ only through the factor $1/\{1 + \exp(\chi_{h',t})\}$. The part of the likelihood that depends on $\tilde{\bm{\alpha}}_{h,h'}$ is therefore
\begin{equation*}
\prod_{t \in \mathcal{E}_h} \frac{\exp(y_{h',t}\, \chi_{h',t})}{1 + \exp(\chi_{h',t})},
\end{equation*}
which is the likelihood of a logistic regression with responses $y_{h',t}$, covariates $\tilde{\bm{z}}_t$ and offsets $-\upsilon_{h',t}$. Following \citet{polson2013}, each factor is written as a mixture over a P\'olya-Gamma variable $\varpi_{h',t} \sim \mathrm{PG}(1, 0)$,
\begin{equation*}
\frac{\exp(y_{h',t}\, \chi_{h',t})}{1 + \exp(\chi_{h',t})} = \frac{1}{2} \exp\big\{(y_{h',t} - \tfrac{1}{2})\, \chi_{h',t}\big\}\, \mathbb{E}\big[\exp(-\varpi_{h',t}\, \chi_{h',t}^2/2)\big],
\end{equation*}
so that, given $\varpi_{h',t}$, the likelihood is Gaussian in $\tilde{\bm{\alpha}}_{h,h'}$. Each destination is then updated in two steps: we draw $\varpi_{h',t} \mid \tilde{\bm{\alpha}}_{h,h'} \sim \mathrm{PG}(1, \chi_{h',t})$ for $t \in \mathcal{E}_h$, and then, combining the Gaussian likelihood with the prior,
\begin{equation}
\begin{aligned}
\tilde{\bm{\alpha}}_{h,h'} \mid \cdots &\sim \mathcal{N}\big(\bm{m}_{h'}, \bm{S}_{h'}\big), \\
\bm{S}_{h'} &= \Big(\sum_{t \in \mathcal{E}_h} \varpi_{h',t}\, \tilde{\bm{z}}_t \tilde{\bm{z}}_t^\top + \bm{\Lambda}_h^{-1}\Big)^{-1}, \qquad
\bm{m}_{h'} = \bm{S}_{h'} \sum_{t \in \mathcal{E}_h} \tilde{\bm{z}}_t \Big(y_{h',t} - \tfrac{1}{2} + \varpi_{h',t}\, \upsilon_{h',t}\Big).
\end{aligned}
\label{eq:app_pg}
\end{equation}
When $\mathcal{E}_h = \emptyset$ or $K = 2$, the coefficients of origin regime $h$ do not enter the likelihood and are drawn from their prior, as are the coefficients towards inactive destinations.

After these updates, all the coefficients $\tilde{\bm{\alpha}}_{h,h'}$, $h' \leq K$, $h' \neq h$, are updated jointly by one step of elliptical slice sampling.

\paragraph{Sampling the horseshoe scales.}
Each half-Cauchy scale is written through an auxiliary variable \citep{makalic2015}, so that, for instance, $\lambda^2_{\psi,h} \mid \zeta_{\psi,h} \sim \mathcal{IG}(1/2, 1/\zeta_{\psi,h})$ and $\zeta_{\psi,h} \sim \mathcal{IG}(1/2, 1)$; we write $\zeta_{\beta,h,l}$, $\zeta_{\alpha,h,r}$, $\zeta_1$ and $\zeta_2$ for the auxiliary variables of $\lambda_{\beta,h,l}$, $\lambda_{\alpha,h,r}$, $\xi_1$ and $\xi_2$. Many coefficients that share these scales do not enter the likelihood: those of the regimes that are not occupied, those towards inactive destinations and, for each origin regime and covariate, the common level of the slopes, $\bar{\alpha}_{h,r} = (K-1)^{-1} \sum_{h' \leq K,\, h' \neq h} \alpha_{h,h',r}$ (Section~\ref{sec:latent}). Conditioning on them would slow down the mixing of the scales, so we draw the scales with these coefficients integrated out and then redraw the coefficients from their exact conditionals, a partially collapsed Gibbs step that leaves the posterior invariant \citep{VanDyk2008}.

Let $SS_{h,r} = \sum_{h' \leq K,\, h' \neq h} (\alpha_{h,h',r} - \bar{\alpha}_{h,r})^2$. For each occupied regime $h$, the local scales are drawn from
\begin{equation}
\begin{aligned}
\lambda^2_{\psi,h} \mid \cdots &\sim \mathcal{IG}\Big(1,\ \frac{1}{\zeta_{\psi,h}} + \frac{\psi_h^2}{2\xi_1^2}\Big), \qquad
\lambda^2_{\beta,h,l} \mid \cdots \sim \mathcal{IG}\Big(1,\ \frac{1}{\zeta_{\beta,h,l}} + \frac{\beta_{h,l}^2}{2\xi_2^2}\Big), \\
\lambda^2_{\alpha,h,r} \mid \cdots &\sim \mathcal{IG}\Big(\frac{K-1}{2},\ \frac{1}{\zeta_{\alpha,h,r}} + \frac{SS_{h,r}}{2\xi_2^2}\Big),
\end{aligned}
\label{eq:app_local}
\end{equation}
the last one only when $K \geq 2$, while for the other regimes they are drawn from $\mathcal{IG}(1/2, 1/\zeta)$, with $\zeta$ the corresponding auxiliary variable. Every auxiliary variable is drawn from $\zeta \mid \lambda^2 \sim \mathcal{IG}(1, 1 + 1/\lambda^2)$, and the same holds for $\zeta_1$ and $\zeta_2$ given $\xi_1^2$ and $\xi_2^2$. The global scales are drawn from
\begin{equation}
\begin{aligned}
\xi_1^2 \mid \cdots &\sim \mathcal{IG}\Big(\frac{C + 1}{2},\ \frac{1}{\zeta_1} + \frac{1}{2} \sum_{h} \frac{\psi_h^2}{\lambda^2_{\psi,h}}\Big), \\
\xi_2^2 \mid \cdots &\sim \mathcal{IG}\Big(\frac{n_2 + 1}{2},\ \frac{1}{\zeta_2} + \frac{1}{2} \sum_{h} \sum_{l=1}^{p_q} \frac{\beta_{h,l}^2}{\lambda^2_{\beta,h,l}} + \frac{1}{2} \sum_{h} \sum_{r=1}^{p_\omega} \frac{SS_{h,r}}{\lambda^2_{\alpha,h,r}}\Big),
\end{aligned}
\label{eq:app_global}
\end{equation}
where the sums over $h$ run over the occupied regimes, $n_2 = C\, p_q + C \max(K-2, 0)\, p_\omega$ and the last sum is omitted when $K = 1$. Finally, the levels are redrawn from $\bar{\alpha}_{h,r} \sim \mathcal{N}(0, \lambda^2_{\alpha,h,r}\xi_2^2 / (K-1))$, keeping the deviations $\alpha_{h,h',r} - \bar{\alpha}_{h,r}$ fixed, and the other coefficients that do not enter the likelihood are drawn from their prior at the new scales.

\paragraph{Birth and death of empty regimes.}
A birth is proposed with probability $p_b(K)$, equal to $1$ when $K = 1$, to $0$ when $K = M$ and to $1/2$ otherwise, and a death with probability $p_d(K) = 1 - p_b(K)$. A birth activates a new empty regime $l$, and a death deactivates a regime $l$ chosen uniformly among the $K - C$ empty ones. Since the labels carry no information, after each move the regimes are relabelled so that the active ones remain the first, the new regime taking a label chosen uniformly among $1, \dots, K+1$. In both moves, the donor $h$ is an occupied regime chosen with probability proportional to $(1 + n_{\to h})^{-1}$, where $n_{\to h}$ is the number of entries into $h$, which favours donors with few entries. Let $\mathcal{J}$ be the active regimes, other than $h$ and $l$, that the chain leaves at least once, $n_{j \to h}$ the number of transitions from $j$ to $h$, and $I_h = \mathds{1}\{\mathcal{E}_h \neq \emptyset\}$. In a birth, for every $j \in \mathcal{J}$ we draw $w_j \sim \mathrm{Beta}(n_{j \to h} + 1, 1)$ and set
\begin{equation*}
\alpha'_{j,h,0} = \alpha_{j,h,0} + \log w_j, \qquad \alpha'_{j,l,0} = \alpha_{j,h,0} + \log(1 - w_j),
\end{equation*}
so that $\exp(\alpha'_{j,h,0}) + \exp(\alpha'_{j,l,0}) = \exp(\alpha_{j,h,0})$. If $I_h = 1$, we also draw $\alpha'_{h,l,0} \sim \mathcal{N}(\vartheta_{hl}, 1)$, with $\vartheta_{hl} = \log \sum_{k \leq K,\, k \neq h} \exp(\alpha_{h,k,0}) - 6$, so that $l$ receives a small share of the exits from $h$. A death applies the inverse map, $\alpha_{j,h,0} = \log\{\exp(\alpha'_{j,h,0}) + \exp(\alpha'_{j,l,0})\}$, and, if accepted, the coefficients towards the now inactive $l$ are drawn from their prior. A birth is accepted with probability $\min(1, A_b)$, with
\begin{equation}
\begin{aligned}
A_b ={}& \prod_{t \in \mathcal{E}} \frac{\omega'_{t,u_{t-1},u_t}}{\omega_{t,u_{t-1},u_t}}
\cdot \frac{P_K(K+1)}{P_K(K)} \cdot \frac{K}{K - C + 1} \cdot \frac{p_d(K+1)}{p_b(K)}
\cdot \bigg[\frac{\phi(\alpha'_{h,l,0};\, 0, \sigma^2_\alpha)}{\phi(\alpha'_{h,l,0};\, \vartheta_{hl}, 1)}\bigg]^{I_h} \\
&\cdot \prod_{j \in \mathcal{J}} \frac{\phi(\alpha'_{j,h,0};\, 0, \sigma^2_\alpha)\, \phi(\alpha'_{j,l,0};\, 0, \sigma^2_\alpha)}{\phi(\alpha_{j,h,0};\, 0, \sigma^2_\alpha)\, \mathrm{Beta}(w_j;\, n_{j \to h} + 1, 1)\, w_j (1 - w_j)},
\end{aligned}
\label{eq:app_birth}
\end{equation}
where $\phi(\cdot\,; m, s^2)$ is the normal density, $\omega'$ are the switching probabilities after the birth and $1/\{w_j(1-w_j)\}$ is the Jacobian of the map. The factor $K/(K-C+1)$ collects the prior of $u_0$ and the probabilities of choosing the label of $l$ in the two directions. A death is accepted with probability $\min(1, A_b^{-1})$, with $A_b$ computed from the state after the death. When $K = 1$ the switching probabilities are not defined, and the first product in \eqref{eq:app_birth} is replaced by $\prod_{t=1}^{T} (1 - q_{t,u_{t-1}})$, the probability of staying at every time once a second regime exists.

\paragraph{Split and merge.}
The move relabels whole sequences, that is, stretches of $(u_0, \dots, u_T)$ spent in the same regime, so that the dwell-times do not change. A split is proposed with probability $p_s(K)$, equal to $1$ when $K = 1$, to $0$ when $K = M$ and to $0.5$ otherwise, and a merge with probability $1 - p_s(K)$. In a split, the regime $h$ is chosen uniformly among the active regimes with at least two sequences and the new regime $l$ is labelled as in a birth; in a merge, the ordered pair $(h, l)$, with $l$ merged into $h$, is chosen uniformly among the pairs of occupied regimes that are never adjacent in the path. The local scales of $l$ are proposed on the log scale around those of $h$, with standard deviation $0.5$, and their auxiliary variables from their full conditionals. Two anchor sequences keep their labels during the move: the one that goes to $l$ is chosen with probability proportional to its length, and the one that stays with $h$ uniformly among the others.

Following \citet{Jain2007}, the proposal is built in two phases. In the launch, the parameters of both regimes start from those of $h$; the parameters of $l$ are first moved towards its anchor by two Gibbs updates of $(\bm{\Sigma}_l, \bm{\mu}_l, \bm{\eta}_l, \tau_l)$ and five Metropolis steps on $\rho_l$; then each other sequence $i$, which spans the times $\underline{t}_i, \dots, \overline{t}_i$, is assigned to $k \in \{h,l\}$ with probability proportional to $\exp\{\mathrm{Em}_i(\bm{\theta}_k) + \mathrm{Hz}_i(\beta_{k,0}, \psi_k, \bm{\beta}_k)\}$, where
\begin{equation*}
\begin{aligned}
\mathrm{Em}_i(\bm{\theta}_k) &= \sum_{t = \max(\underline{t}_i, 1)}^{\overline{t}_i} \log f\big(\bm{y}_t \mid \bm{y}_{<t}, \bm{\theta}_k\big), \\
\mathrm{Hz}_i(\beta_{k,0}, \psi_k, \bm{\beta}_k) &= \sum_{t = \underline{t}_i + 1}^{\overline{t}_i} \log(1 - q_{t,k}) + \mathds{1}\{\overline{t}_i < T\} \log q_{\overline{t}_i + 1,k},
\end{aligned}
\end{equation*}
are the log-likelihoods of its displacements and of its dwell-time when the sequence is assigned to $k$, with $q_{t,k}$ given by \eqref{eq:hazard} with the coefficients of $k$. Three scans composed of one Gibbs update of $(\bm{\Sigma}_k, \bm{\mu}_k, \bm{\eta}_k, \tau_k)$, five Metropolis steps on $\rho_k$, two elliptical slice sampling steps on $(\beta_{k,0}, \psi_k, \bm{\beta}_k)$ and a new assignment are done for both regimes. In a final scan, the sequences are assigned once more and, for each regime, $\rho_k$ is drawn from a mixture that gives weight $0.9$ to the proposal described in Section~\ref{app:emission}, centred at its launch value and with half-width equal to the current half-width of the update of $\rho_h$, but not smaller than $0.005$, and $0.1$ to the prior \eqref{eq:rho_prior}; then $\bm{\mu}_k$, $\bm{\eta}_k$, $\tau_k$ and $\bm{\Sigma}_k$ are drawn from the full conditionals of Section~\ref{app:emission}, restricted to the sequences of $k$, and the hazard coefficients from a normal distribution centred at their launch value, with precision matrix equal to the negative Hessian of their log full conditional at that value. Only the density of the final scan enters the acceptance probability, since a launch is generated in both directions and the densities of the launches cancel \citep{Jain2007}. The intercepts of the switching probabilities are split as in a birth, with $w_j \sim \mathrm{Beta}(n'_{j \to h} + 1, n'_{j \to l} + 1)$, where $n'_{j \to k}$ counts the transitions from $j$ to the sequences assigned to $k$; the slopes are split as $\bm{\alpha}'_{j,h} = \bm{\alpha}_{j,h} - (1 - w_j)\bm{\epsilon}_j$ and $\bm{\alpha}'_{j,l} = \bm{\alpha}_{j,h} + w_j \bm{\epsilon}_j$, with $\bm{\epsilon}_j \sim \mathcal{N}(\bm{0}, 0.1^2 \mathbf{I})$; if the chain leaves $l$, the coefficients from $l$ to the other active regimes are set equal to those from $h$ plus independent $\mathcal{N}(0, 0.3^2)$ noise, and $\alpha'_{l,h,0} \sim \mathcal{N}(\vartheta_{lh}, 1)$, with $\vartheta_{lh}$ defined as $\vartheta_{hl}$ on the coefficients from $l$. A merge applies the inverse map. The split is accepted with probability $\min(1, A_s)$, with
\begin{equation}
A_s = \frac{p(\mathcal{S}' \mid \text{data})}{p(\mathcal{S} \mid \text{data})} \cdot \frac{1 - p_s(K+1)}{p_s(K)} \cdot \frac{(K + 1)\, n_A(\mathcal{S})}{n_B(\mathcal{S}')} \cdot \frac{q^{\mathrm{m}}(\mathcal{S} \mid \mathcal{S}')}{q^{\mathrm{s}}(\mathcal{S}' \mid \mathcal{S})} \cdot \prod_{j \in \mathcal{J}} \frac{1}{w_j(1 - w_j)},
\label{eq:app_split}
\end{equation}
where $\mathcal{S}$ and $\mathcal{S}'$ are the current and the proposed states of the chain, $n_A(\mathcal{S})$ is the number of regimes that can be split in $\mathcal{S}$, $n_B(\mathcal{S}')$ the number of pairs that can be merged in $\mathcal{S}'$ and $K+1$ the number of labels available for $l$. The terms $q^{\mathrm{s}}$ and $q^{\mathrm{m}}$ collect the densities of the final scans, of the assignment of the sequences, of the anchors, of the scales of $l$ and of the auxiliary variables of the switching coefficients, each in the direction of the split and of the merge, respectively. A merge is accepted with probability $\min(1, A_s^{-1})$.

\subsection{Emission parameters}
\label{app:emission}

In the full conditionals below, $\bm{V}_{t,h}^{-1} = R(\rho_h\phi_{t-1})\, \bm{\Sigma}_h^{-1}\, R^\top(\rho_h\phi_{t-1})$ is the precision matrix of \eqref{eq:stap_dist}. For the regimes with $N_h = 0$ the full conditionals below reduce to the prior.

\paragraph{Sampling $\bm{\mu}_h$, $\bm{\eta}_h$, $\tau_h$ and $\bm{\Sigma}_h$.}
As in \citet{Mastrantonio2022a}, these parameters have closed-form full conditionals. With $\bm{r}^{\mu}_t = \bm{y}_t - \rho_h R(\phi_{t-1})\bm{\eta}_h + (1 - \rho_h)\tau_h \bm{s}_t$,
\begin{equation}
\begin{aligned}
\bm{\mu}_h \mid \cdots &\sim \mathcal{N}\big(\bm{m}_\mu, \bm{W}_\mu\big), \\
\bm{W}_\mu &= \Big((1-\rho_h)^2\tau_h^2 \sum_{t \in \mathcal{T}_h} \bm{V}_{t,h}^{-1} + \sigma_\mu^{-2}\mathbf{I}\Big)^{-1}, \qquad
\bm{m}_\mu = \bm{W}_\mu (1-\rho_h)\tau_h \sum_{t \in \mathcal{T}_h} \bm{V}_{t,h}^{-1}\, \bm{r}^{\mu}_t.
\end{aligned}
\label{eq:app_mu}
\end{equation}
With $\bm{r}^{\eta}_t = \bm{y}_t - (1 - \rho_h)\tau_h(\bm{\mu}_h - \bm{s}_t)$,
\begin{equation}
\begin{aligned}
\bm{\eta}_h \mid \cdots &\sim \mathcal{N}\big(\bm{m}_\eta, \bm{W}_\eta\big), \\
\bm{W}_\eta &= \Big(\rho_h^2 \sum_{t \in \mathcal{T}_h} R^\top(\phi_{t-1})\bm{V}_{t,h}^{-1}R(\phi_{t-1}) + \sigma_\eta^{-2}\mathbf{I}\Big)^{-1}, \qquad
\bm{m}_\eta = \bm{W}_\eta\, \rho_h \sum_{t \in \mathcal{T}_h} R^\top(\phi_{t-1})\bm{V}_{t,h}^{-1}\, \bm{r}^{\eta}_t.
\end{aligned}
\label{eq:app_eta}
\end{equation}
With $\bm{r}^{\tau}_t = \bm{y}_t - \rho_h R(\phi_{t-1})\bm{\eta}_h$ and $\bm{g}_t = (1 - \rho_h)(\bm{\mu}_h - \bm{s}_t)$, the full conditional of $\tau_h$ is the normal distribution with variance $v_\tau = (\sum_{t \in \mathcal{T}_h} \bm{g}_t^\top \bm{V}_{t,h}^{-1} \bm{g}_t)^{-1}$ and mean $m_\tau = v_\tau \sum_{t \in \mathcal{T}_h} \bm{g}_t^\top \bm{V}_{t,h}^{-1} \bm{r}^{\tau}_t$, truncated to $(0,1)$; when $\rho_h = 1$, $\tau_h$ does not enter the likelihood and is drawn from $\mathrm{U}(0,1)$. With the residuals $\bm{e}_t = \bm{y}_t - \bm{M}_{t,h}$,
\begin{equation}
\bm{\Sigma}_h \mid \cdots \sim \mathcal{IW}\Big(\nu + N_h,\ \bm{\Psi} + \sum_{t \in \mathcal{T}_h} R^\top(\rho_h\phi_{t-1})\, \bm{e}_t \bm{e}_t^\top R(\rho_h\phi_{t-1})\Big).
\label{eq:app_sigma}
\end{equation}

\paragraph{Sampling $\rho_h$.}
Let $\Delta$ be the current half-width of the proposal and $\delta_0 = 0.025$ the extension of the support. We draw $U$ uniformly on $(a, b)$, with $a = \max(-\delta_0, \rho_h - \Delta)$ and $b = \min(\rho_h + \Delta, 1 + \delta_0)$, and propose $\rho^*_h = 0$ if $U \leq 0$, $\rho^*_h = 1$ if $U \geq 1$ and $\rho^*_h = U$ otherwise. The proposal therefore has density $1/(b - a)$ on $(0,1) \cap (a,b)$ and masses $\{\min(0, b) - a\}/(b - a)$ at $0$, when $a < 0$, and $\{b - \max(1, a)\}/(b - a)$ at $1$, when $b > 1$. Since $a$ and $b$ depend on the current value, the proposal is not symmetric, and the acceptance probability is
\begin{equation}
\min\bigg\{1,\ \prod_{t \in \mathcal{T}_h} \frac{f(\bm{y}_t \mid \bm{y}_{<t}, \bm{\theta}^*_h)}{f(\bm{y}_t \mid \bm{y}_{<t}, \bm{\theta}_h)} \cdot \frac{p(\rho^*_h)\, q(\rho_h \mid \rho^*_h)}{p(\rho_h)\, q(\rho^*_h \mid \rho_h)}\bigg\},
\label{eq:app_rho}
\end{equation}
where $\bm{\theta}^*_h$ is $\bm{\theta}_h$ with $\rho_h$ replaced by $\rho^*_h$, $q$ is the proposal and $p$ the prior \eqref{eq:rho_prior}, both with respect to the same mixed measure. After the $n$-th update, the half-width is adapted on the log scale, $\log \Delta \leftarrow \log \Delta + \gamma_n(\alpha_n - 0.44)$, where $\alpha_n$ is the acceptance probability and $\gamma_n = 500/(1000 + n)$ \citep{Andrieu2008}, and is then restricted to $[10^{-3}, 0.25]$. Since this half-width can become small, each update is followed by a second Metropolis--Hastings step with the same proposal and a half-width chosen at random among $0.1$, $0.3$ and $0.5$, each with probability about $1/3$, which is not adapted.

\paragraph{Sampling $\phi_0$ and the missing values.}
The direction $\phi_0$ enters only the density of $\bm{y}_1$, and its uniform prior cancels in the acceptance probability. It is updated by a random walk Metropolis step with a normal increment, wrapped to $[-\pi, \pi)$, whose variance is the product of a running estimate of the variance of the chain and of a scale adapted towards an acceptance rate of $0.44$, with $\gamma_n$ as above.

A missing location $\bm{s}_t$ enters the densities of $\bm{y}_{t-1}$, $\bm{y}_t$ and $\bm{y}_{t+1}$, directly or through the directions $\phi_{t-1}$ and $\phi_t$. It receives a uniform prior on the smallest rectangle that contains the observed locations, and it is updated by an adaptive Metropolis step \citep{Andrieu2008}, with a bivariate normal increment whose covariance matrix is the product of a running estimate of the covariance of the chain and of a scale adapted towards an acceptance rate of $0.234$. A missing value of a covariate receives a discrete uniform prior on the values observed for the same covariate. The proposal moves it to the next lower or the next higher of these values, with equal probabilities, or to the only neighbour at the two ends, and the acceptance probability is the ratio of $\gamma_{t,u_{t-1},u_t}(K)$ under the proposed and the current value, times the proposal ratio $2^{\mathds{1}\{\text{proposed value at an end}\} - \mathds{1}\{\text{current value at an end}\}}$. When the same covariate enters both $\bm{x}_t$ and $\bm{z}_t$, as in our applications, it is updated once and changes both.

\end{document}